\documentclass[pdflatex,sn-nature]{sn-jnl}

\usepackage{graphicx}%
\usepackage{multirow}%
\usepackage{amsmath,amssymb,amsfonts}%
\usepackage{amsthm}%
\usepackage{mathrsfs}%
\usepackage[title]{appendix}%
\usepackage{xcolor}%
\usepackage{textcomp}%
\usepackage{manyfoot}%
\usepackage{booktabs}%
\usepackage{algorithm}%
\usepackage{algorithmicx}%
\usepackage{algpseudocode}%
\usepackage{listings}%

\usepackage{subcaption} 
\usepackage{blindtext} 
\usepackage{CJKutf8} 

\begin{document}

\title[Article Title]{Staged vocal development under social co-adaptation in marmosets and humans}

\author*[1]{\fnm{Bin} \sur{Wu}} \email{bin.wu@riken.jp, wubin7416850@outlook.com}

\author[1,2]{\fnm{Shinnosuke} \sur{Takamichi}}

\author[3]{\fnm{Jay P.} \sur{Nakamura}}

\author[4]{\fnm{Akiko} \sur{Uematsu}}

\author[3]{\fnm{Moe} \sur{Nakanishi}}

\author[5]{\fnm{Takuya} \sur{Hayashi}}

\author[3]{\fnm{Reiko} \sur{Mazuka}}

\author[3]{\fnm{Tomomi} \sur{Shimogori}}

\author[1,6]{\fnm{Sakriani} \sur{Sakti}}

\author*[1,6,7]{\fnm{Satoshi} \sur{Nakamura}} \email{dr.satoshi.nakamura.naist@gmail.com}

\affil[1]{\orgdiv{Natural Language Understanding Team}, \orgname{RIKEN Center for Advanced Intelligence Project}, \orgaddress{\city{Tokyo}, \country{Japan}}}

\affil[2]{\orgdiv{Department of Information and Computer Science}, \orgname{Keio University}, \orgaddress{\city{Yokohama}, \country{Japan}}}

\affil[3]{\orgdiv{Laboratory for Molecular Mechanisms of Brain Development}, \orgname{RIKEN Center for Brain Science}, \orgaddress{\city{Wako}, \country{Japan}}}

\affil[4]{\orgdiv{Section of Brain Function Information}, \orgname{National Institute for Physiological Sciences}, \orgaddress{\city{Okazaki}, \country{Japan}}}

\affil[5]{\orgdiv{Laboratory for Brain Connectomics Imaging}, \orgname{RIKEN Center for Biosystems Dynamics Research}, \orgaddress{\city{Kobe}, \country{Japan}}}

\affil[6]{\orgdiv{Division of Information Science, Graduate School of Science and Technology}, \orgname{Nara Institute of Science and Technology}, \orgaddress{\city{Ikoma}, \country{Japan}}}

\affil[7]{\orgdiv{School of Artificial Intelligence}, \orgname{The Chinese University of Hong Kong, Shenzhen}, \orgaddress{\city{Shenzhen}, \country{China}}}

\abstract{Humans and marmoset monkeys, separated by ${\sim}$35~million years of evolution, are cooperative breeders that engage in vocal turn-taking. Yet whether their infants exhibit similar vocal development under naturalistic family interaction remains unclear. Prior lab studies characterized marmoset vocal development under social isolation or visual separation from parents, eliciting long-distance phee calls (over 95\% of vocalizations by two months~\cite{Takahashi2015developmental}) and establishing a phee-centered account that may not fully generalize to natural interaction. We recorded six marmoset infants continuously through postnatal days~0--104---every vocalization, day and night, with parents and infant housed together---yielding 5{,}095{,}407 calls. The developmental repertoire differs sharply in natural contexts: close-range trills outnumber phees roughly 12:1 in parent--infant turn-taking and dominate throughout.

Using a single self-supervised neural network (masked autoencoder) applied identically to marmoset and human recordings (five human infants with families over 50~postnatal months; 629{,}515 verbal and 9{,}031 affective vocalizations), we found parallel-staged affective development across species; human verbal development continues, with early stage boundaries aligned to affective ones.

Parent--infant turn-taking exhibits acoustic adaptation toward the partner, beyond temporal contingency alone.
This bidirectional adaptation tracks human perceptual discriminability and marmoset communicative function.

Longitudinal MRI (117~scans, 52~human infants) reveals that vocalization-circuit developmental boundaries correspond to vocal behavioral stages.

These findings suggest a staged developmental architecture accompanied by social vocal co-adaptation across species---a broadly similar social-developmental pattern. The shared social-developmental architecture observed across species separated by ${\sim}$35~million years of evolution provides empirical support for the hypothesized convergent evolution~\cite{Ghazanfar2014evolution,Jarvis2006Selection} of socially guided vocal learning mechanisms~\cite{GrosLouis2014Maternal,Takahashi2017Vocal} under cooperative-breeding selection pressures~\cite{Ghazanfar2014evolution}.}



\maketitle

\pagebreak
\section{Introduction}
\label{sec:intr}
Common marmosets (\textit{Callithrix jacchus}) and humans are cooperative breeders that engage in vocal turn-taking, despite roughly 35~million years~\cite{Miller2016Marmosets} of independent evolution. Marmosets rear infants cooperatively in family groups, with care shared beyond the mother, exchanging calls across a varied repertoire. These prosocial, highly vocal traits, shared with humans, are far less developed in our closest great-ape relatives~\cite{Ghazanfar2014evolution}. 

Laboratory studies of marmoset turn-taking, mainly using elicited phee calls, have advanced our understanding of the sensorimotor basis of vocal interactions~\cite{Miller2006Sensory}, vocal development shaped by parental feedback (unusual among nonhuman primates)~\cite{Takahashi2015developmental}, and a potential link between vocal turn-taking and convergent evolution~\cite{Ghazanfar2014evolution}.
Recent work on interaction under more natural conditions~\cite{Landman2020Close} showed that call distributions differ sharply between laboratory settings (when marmosets were in separate cages 2~m apart with visual occlusion, phees exceeded 95\% of vocalizations~\cite{Miller2006Sensory,Takahashi2015developmental}) and close-range settings (when marmosets were within 0.3~m with visual access, trills dominated).
Social context, such as isolation level, alters not only the call-type distribution but also call-type acoustics: peak frequency, frequency range, and amplitude for phee, and fundamental frequency for trill~\cite{Landman2020Close}. This motivates examining vocal development under parent–infant interaction in more natural environments---such as the family cages marmosets inhabit daily---and comparing it with human development under close-range family communication.

\begin{figure}[t]
  \centering
  \includegraphics[width=0.95\linewidth]{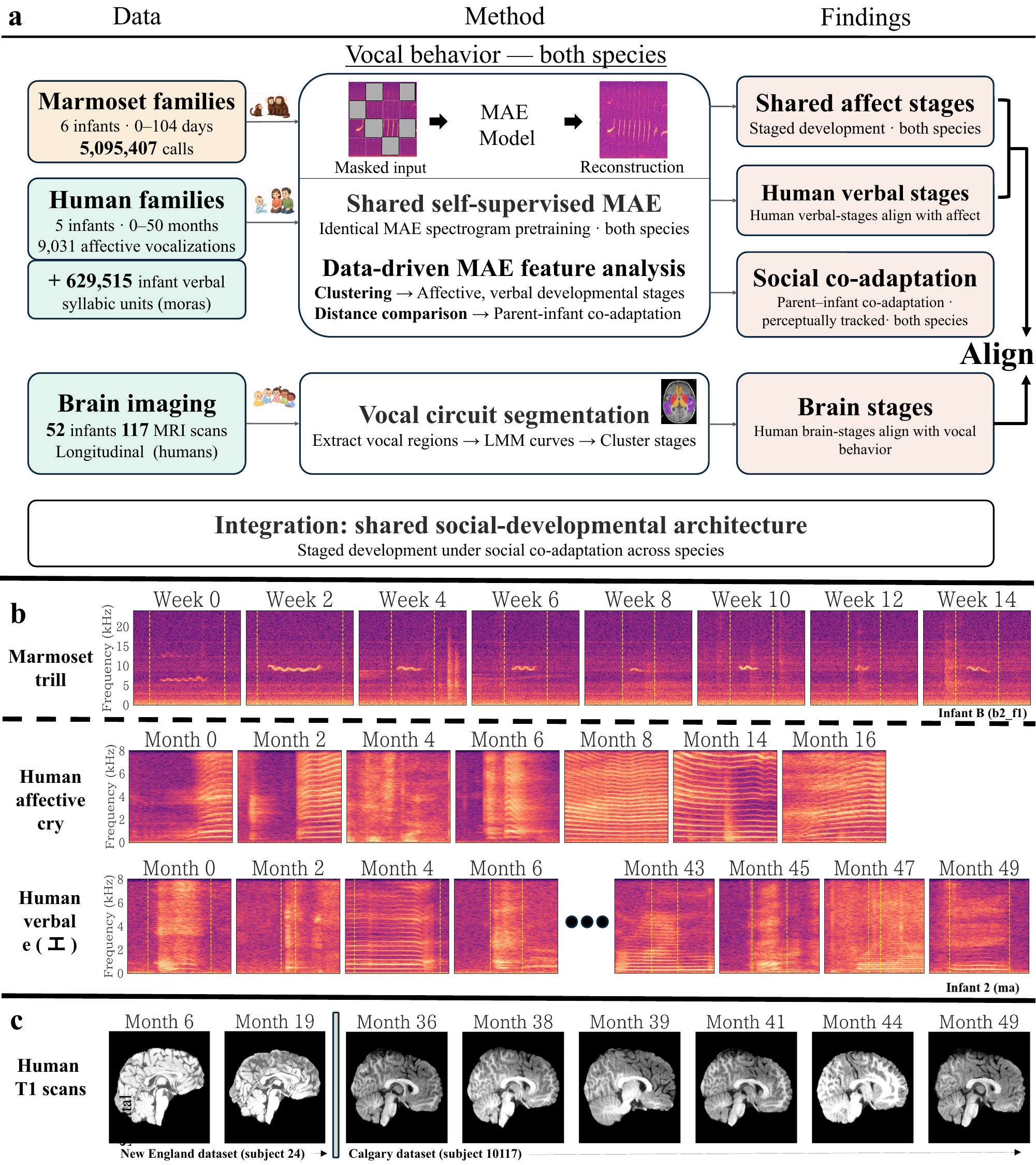}
  \caption{\small \textbf{Research overview and longitudinal multimodal data.} \textbf{a},~Overview of staged vocal development under social parent--infant co-adaptation shared by both species. We used a masked autoencoder (MAE) model pretrained to reconstruct masked portions of vocal spectral segments from spontaneous family recordings. We studied vocal development through MAE feature clustering and vocal co-adaptation through MAE feature-distance comparisons. We find (1)~parallel affective vocal-developmental stages in marmosets and humans, (2)~alignment of human affective, verbal, and brain-structure stages, and (3)~cross-species parent--infant vocal co-adaptation during turn-taking. \textbf{b},~Longitudinal vocalizations of marmoset and human families (marmoset infants A–F; human infants 1–5): each vocal segment is the one closest to the MAE t-SNE feature centroid, computed weekly for marmosets or monthly for humans. Typical vocalizations include marmoset close-contact trills, human affective cries, and human verbal e(\begin{CJK}{UTF8}{min}\text{エ}\end{CJK})-like moras, the most frequent early verbal type. Yellow dashed lines indicate vocalization boundaries from MAE prediction and Kaldi~\cite{Povey2011Kaldi} forced alignment. \textbf{c},~Longitudinal T1-weighted scan examples from two complementary datasets (New England, earlier ages; Calgary, later ages).}
  \label{fig:overview}
\end{figure}

To study the development under family communication, we traced full-day vocal behavior across the first 15~postnatal weeks from our marmoset sound-proof family recordings (highly voluble, ${\sim}560$~calls/h averaged over families) and monthly manually annotated verbal and affective vocalizations (laughter, fussing, and crying) across roughly the first 50~postnatal months from human natural family recordings~\cite{Amano2009Development} (Fig.~\ref{fig:overview}; Extended Data Table~\ref{etab:data_stat}).

Marmoset and human vocalizations differ sharply in acoustic structure (Extended Data Fig.~\ref{efig:data_example}): marmoset calls are discrete and higher-frequency with little syntactic context~\cite{Agamaite2015quantitative}; human vocalizations are continuous and syntactically complex. Family vocalizations are spontaneous, and immature infant vocalizations often do not map cleanly onto adult categories. To analyze such variable vocalizations across both species within one framework, we used a single self-supervised masked autoencoder (MAE) model~\cite{He2022Masked} that reconstructs masked spectrogram segments without labels, requiring no predefined categories (Fig.~\ref{fig:overview}; Extended Data Fig.~\ref{efig:model}).

With the validated shared MAE feature representation (Section~\ref{sec:mae_feature}), we asked two questions. First, do marmosets and humans show structured vocal development under natural family interaction (Section~\ref{sec:development})? We hypothesized that each species' vocal development is organized into distinct stages, statistically separable from random temporal structure, without assuming identical trajectories, stage content, or timing. As a complementary analysis, we examined whether developmental stages of human vocalization coincide with those of vocalization-related brain circuits (Section~\ref{sec:development}). Second, do parents and infants of both species acoustically adapt to each other during contingent vocal exchanges (Section~\ref{sec:coadaptation})? We hypothesized that during contingent exchanges, a partner’s immediate reply is acoustically closer to the initiator’s vocalization than to the partner’s typical vocalization of the same type (an age-matched baseline).

Using the MAE features as acoustic behavior summaries, we found the staged developmental trajectories for both species (Fig.~\ref{fig:dev_marmoset}a; Extended Data Fig.~\ref{efig:dev_human_trajectories}). In humans, these vocal stages align with MRI stages of vocal circuits, linking vocal milestones to neural development.

We further find bidirectional vocal adaptation during contingent parent--infant communication in both species. In marmosets, this vocal adaptation extends beyond the temporal contingency established in prior turn-taking work~\cite{Takahashi2015developmental,Takahashi2017Vocal}. In humans, the adaptation is reminiscent of infant vocal imitation (infant-to-parent) and parental vocal accommodation or infant-directed speech (parent-to-infant). Vocal adaptation during contingent exchange is a shared feature of early parent--infant communication in both species; such adaptation may reflect experience-dependent vocal accommodation in response to a partner's input.

Together, these shared developmental and interactive characteristics (Fig.~\ref{fig:overview}a) suggest a broadly similar social-developmental pattern that could provide developmental evidence consistent with the proposed convergent evolution~\cite{Ghazanfar2014evolution} of vocal behavior in these two cooperative-breeding lineages.

\section{Beyond lab paradigms: analysis of naturalistic family vocalization with a shared MAE model}
\label{sec:mae_feature}

\subsection{Vocal behavior differs between laboratory and family contexts}
As in humans~\cite{Peterson1952Control,Sy2023Measuring}, marmosets in controlled lab paradigms---social isolation~\cite{Zhang2018Automatic}, visual barriers~\cite{Takahashi2015developmental}, close-range interaction~\cite{Landman2020Close}---show constrained, distinct vocal behaviors~\cite{Landman2020Close,Takahashi2015developmental} relative to natural settings. For example, in a lab setting with auditory but not visual contact with a parent, phee calls rose to over 95\% of all vocalizations by 2~months~\cite{Takahashi2015developmental}. In our family setting, with more natural behavior and closer communication, trills instead dominate throughout development: (1) leading vocalization counts (Extended Data Fig.~\ref{efig:decline}) and (2) reaching a trill-to-phee interaction ratio of~12 in contingent parent--infant exchanges across the pooled families, consistent with trills as the major close-range vocalization in adult exchanges~\cite{Landman2020Close}. Our full-day recordings in captive family cages capture more naturalistic behavior from both infants and parents, including parental caregiving, feeding, and infant exploration absent from laboratory paradigms.

\subsection{A shared MAE representation captures vocal structure in both species}
Our vocal behavior analysis requires a model robust to spontaneous vocal variability and family noise, and one that does not rely on predefined categories that immature infant vocalizations may not fit. We trained a single self-supervised MAE model from spectrograms without categorical labels, inspired by the success of self-supervised methods in human speech modeling~\cite{Hsu2021Hubert,Yang2021SUPERB}.
We validated the MAE features for marmoset analysis (Extended Data Fig.~\ref{efig:model}; Method sections~\ref{sec:mae_pretraining},~\ref{sec:mae_evaluation}), specifically their reliability and how well they preserve call and caller information, in three ways.

First, MAE features are information-rich: with an identical Transformer model, MAE features outperformed spectral features for call segmentation (calls vs.\ background) and classification (call types), and our MAE-feature Transformer outperformed both CNN and the Deep Audio Segmenter (DAS) baselines~\cite{Steinfath2021Fast} (Extended Data Fig.~\ref{efig:model}b). Second, MAE features are information-robust: an independent study~\cite{Wu2025Learning} used the same frozen extractor pretrained on our data. The extracted features improved not only segmentation and classification but also caller identification on an independent, low-resource, noisy, open-source marmoset dataset~\cite{Landman2020Close} with different model architectures~\cite{Wu2025Learning}, demonstrating robustness across noise conditions, recording devices, and architectures.
Third, MAE features are specifically robust to family noise in our analyzed recordings: our MAE-feature Transformer eliminated a systematic CNN confusion between marmoset phee calls and the constant-frequency fan noise of full-day recording booths (Extended Data Fig.~\ref{efig:model}c): a distinction that is acoustically subtle but biologically critical, since phee is the contact call and its accurate identification underpins downstream developmental and co-adaptation analyses.

Besides reliability, our MAE features are general: additionally pretraining on diverse ImageNet images improves segmentation, classification (Extended Data Fig.~\ref{efig:model}b), and caller identification~\cite{Wu2025Learning}, and may generalize across sharply different spectral structures of marmoset and human vocalizations. Moreover, using domain-general ImageNet pretraining rather than alternative human-speech pretraining avoids importing human-specific vocal structure, which could confound cross-species comparison.

We use the MAE model as a measuring method: it converts each vocalization into a point in a feature space, so that ``sounds similar'' becomes ``lies nearby.'' It is trained purely by reconstructing masked spectrogram patches---with no developmental, age, or vocalizer labels---so the features encode no imposed developmental or interaction structure; any such structure we later recover reflects the vocalizations, not the model. We use MAE feature clustering to test staged development (Section~\ref{sec:development}) and MAE feature-distance comparison to test parent--infant adaptation (Section~\ref{sec:coadaptation}).

\section{Developmental dynamics}
\label{sec:development}
\subsection{Three stages of marmoset vocal development}
\label{sec:marmoset3stages}
Marmosets show three stages of vocal development in weekly MAE t-SNE feature centroids and distributions. Fig.~\ref{fig:dev_marmoset}a shows the developmental trajectory of feature centroids for infant~B's family (marmoset infants are labelled A–F and human infants 1–5 throughout; $n = 1{,}075{,}464$ calls) across the complete postnatal days~0--104: each call type follows a roughly three-stage trajectory, except for the rarely produced ``ek'' and ``ok''. After identifying callers (Method section~\ref{sec:speaker_identification}), we traced individual weekly acoustic changes through the feature distributions of all vocalizations. Fig.~\ref{fig:dev_marmoset}b shows three stages for marmoset infant~B; Fig.~\ref{fig:dev_marmoset}b,c shows that both infant~B ($n = 253{,}233$) and its parents ($n = 822{,}231$) underwent similar stage transitions. Infant distributions progressed from less structured patterns toward stable, adult-like configurations, while parental distributions remained relatively stable yet exhibited subtle adaptation toward the infant (Section~\ref{sec:coadaptation}). These three developmental stages---emergence, dominance, and decline (Extended Data Fig.~\ref{efig:decline})---correspond to the human affective-vocalization pattern (Section~\ref{sec:parallel_stages}).

We quantified stages by hierarchical clustering on daily behavior vectors that combine count ratios (occurrence frequency) and MAE t-SNE features (acoustic structure). We set the number of stages by the Calinski--Harabasz (CH) index, and stage boundaries by minimum classification error (MCE) (Fig.~\ref{fig:dev_marmoset}d; Method section~\ref{sec:stage_quantification}). The CH index identified 2--3 clusters as optimal across the marmoset families of six infants, with index values declining beyond 3~clusters (Fig.~\ref{fig:dev_marmoset}e); infant~A's family contained two single-day outliers (days~24 and~54; Extended Data Fig.~\ref{efig:dev_marmoset}) that shifted its optimum to four. The three-stage assignment across the six families (Fig.~\ref{fig:dev_marmoset}f) achieved MCE error rates between 1.0\% and 10.7\%, with five of six families showing error rates below 8\% (except for infant~D, who died at day~78, limiting the observation period), supporting robust stage identification (per-family details in Extended Data Fig.~\ref{efig:dev_marmoset}).

To test whether the staged structure could arise by chance, we applied a permutation test (Method section~\ref{sec:permutation}): we shuffled the age labels of the daily behavior vectors and recomputed the MCE, repeating 1{,}000~times per family. A stage reflects a period of stable vocal behavior (similar call distribution and acoustics). Shuffling ages disrupts the temporal continuity of such stable behaviors. If the observed stages were a chance clustering artifact, permuted MCE values would match the observed ones. Instead, the observed MCE (1.0--10.7\% across families) was smaller than every one of the 1{,}000 permuted values for every family ($p < 0.001$; median null MCE $\approx 25.3$--$45.7\%$), confirming that the staged structure is not a chance result.

Fig.~\ref{fig:dev_marmoset}g shows the distribution of first and second stage boundaries across the six families (kernel density estimates (KDEs)), with boundary medians at days~19.5 and~49. We defined three approximate developmental stages spanning the first 15~postnatal weeks: days~0--20, 21--50, and 51--104. These transition points at postnatal days~20 and~50 under naturalistic conditions are broadly consistent with the acoustic transitions of developmental dynamics reported in a laboratory setting (Fig.~1B in~\cite{Takahashi2015developmental}).

While underlying biological development is inherently continuous, a staged developmental architecture---comprising statistically stable phases separated by less stable transitions---was identified through data-driven clustering of multi-dimensional acoustic features and call frequency distributions (Fig.~\ref{fig:dev_marmoset}a--c; Extended Data Fig.~\ref{efig:dev_human_trajectories}). We use ``stage'' in the sense of a stable period, not to imply abrupt discrete states. Clustering localizes the best-separating transition points along otherwise continuous trajectories. A permutation test (Methods~\ref{sec:permutation}) confirms this temporal organization is non-random.

\subsection{Shared staged organization of marmoset and human affective vocal development}
\label{sec:parallel_stages}

Primates, including marmosets and humans, share conserved limbic vocal circuits~\cite{Nieder2020neurobiology}, notably the anterior cingulate cortex (ACC)--periaqueductal gray (PAG) pathway~\cite{Juergens2009neural}, that motivate and initiate affective vocalizations~\cite{Juergens2009neural,Ackermann2014Brain} such as laughter, crying, and moaning~\cite{Ackermann2014Brain}.  These vocalizations elicit caregiver responses that reinforce social bonding~\cite{Soltis2004signal,Bowlby1969Attachment}, making them essential early components of parent--infant interaction~\cite{Soltis2004signal} and key precursors to cognitive and verbal development~\cite{Locke1993childs}.

Both human affective vocalizations and marmoset calls showed peak-and-decline developmental dynamics (Extended Data Fig.~\ref{efig:decline}). In manually annotated human family recordings~\cite{Amano2009Development} (Section~\ref{sec:human_recordings}), affective vocalizations comprised the three most frequent non-verbal types: crying, fussing, and laughter. Each followed peak-and-decline dynamics, forming aggregate stages (cry/fussing-dominant, laughter-dominant, and laughter-decline). Verbal vocalizations, by contrast, continued developing without decline through the first 50~postnatal months.

We quantified human affective stages using the same procedure as for marmosets, on monthly behavior vectors (Fig.~\ref{fig:dev_marmoset}d; Method section~\ref{sec:human_stage}). Across human families of the five infants (9{,}031 affective vocalizations), the CH index identified 2--3 clusters as optimal, declining beyond 3~clusters. The exception was infant~5's family (optimum of six), likely due to insufficient data (11 months over a 19-month span). MCE error rates ranged from 0\% to 19.2\% (individual MCE in Extended Data Fig.~\ref{efig:dev_human}a) for three-stage assignment to infants~1--3 and two-stage assignment to infants~4 and~5, who lacked early (infant~4) and late (infant~5) data within the 0--50-month window (hatched grey boxes, Fig.~\ref{fig:dev_alignment}a).

To confirm that the affective stages are not a chance clustering artifact, we ran a permutation test, shuffling the age labels of the monthly behavior vectors and recomputing MCE 1{,}000~times. Observed MCE (0.0--19.2\%) fell below the null distribution in every family ($p \leq 0.001$ for infants~1--4, with no permuted MCE below observed; $p = 0.026$ for infant~5, reflecting its limited data; median null MCE 18.2--43.4\%).

First stage boundaries fall near month~2 or~8, and second boundaries between months~18 and~21 (per-family boundaries and KDEs in Fig.~\ref{fig:dev_alignment}a). These boundaries distribute around canonical developmental milestones: the peak of distressed crying and fussing (${\sim}2$~months)~\cite{Barr2009Effectiveness}, the onset of social laughter (${\sim}8$~months)~\cite{Sroufe1976ontogenesis}, and the onset of the vocabulary spurt (${\sim}18$~months)~\cite{Kuhl2010Brain}.
The resulting three human affective stages---cry-dominant, laughter-dominant, and laughter-decline---split around months~8 and~18 (the month-2 cry peak falling within the cry-dominant stage). These three stages correspond to the marmoset emergence, dominance, and decline stages (Section~\ref{sec:marmoset3stages}).

\subsection{Human affective--verbal alignment}
\label{sec:affective_verbal_alignment}
We quantified verbal stages for the five human infants on monthly behavior vectors (629{,}515 infant moras, Japanese syllable-like units; Method section~\ref{sec:human_stage}), with MCE error rates of 0--17.9\% (per-infant details in Extended Data Fig.~\ref{efig:dev_human}b). We applied a permutation test (Method section~\ref{sec:permutation}) to the verbal stages. Observed MCE (0.0--17.9\%) fell below the null distribution in every infant ($p \leq 0.001$ for infants~1--4, with no permuted MCE below observed; $p = 0.026$ for infant~5, reflecting its limited data; median null MCE 18.2--56.6\%).

Early affective and verbal stages aligned closely across human families (infants~1--5; Fig.~\ref{fig:dev_alignment}a). At the population level, affective and verbal stage boundaries aligned at months~2, 6--8, and 18--23, with additional verbal-only boundaries at months~31 or~49. At the individual level, four of five infants showed temporal coupling (boundary differences within 2~months). 

The validity of affective--verbal alignment depends on whether the shared MAE model adequately handles verbal complexity (299~mora types vs.\ 3~human affective and 10~marmoset call types in our data, immature moras embedded in continuous speech with coarticulation, and grammar). We applied MCE-based stage quantification on monthly acoustic vectors (4~stages for infants~1--3, 3~stages for infant~4 with missing early recordings, and 2~stages for infant~5 with missing later recordings), where the acoustic vector is the concatenation of MAE t-SNE features of the $k$ most frequent moras ($k = 1$--$300$).

We found that acoustic stages based on MAE features coincide with perceptually defined infant verbal stages~\cite{Kuhl2010Brain,Oller1980Emergence,Stark1980Stages} (Fig.~\ref{fig:dev_alignment}b). Aggregating across families and $k$ values, we obtained distributions of three stage boundaries: the first boundary distribution ($n = 1{,}500$, $\mu = 8.2$~months) centers around the onset of babbling~\cite{Oller1980Emergence,Stark1980Stages}; the second ($n = 1{,}200$, $\mu = 22.4$~months) around the vocabulary spurt~\cite{Kuhl2010Brain}; and the third ($n = 900$, $\mu = 37.1$~months) within the syntactic flourishing period~\cite{Kuhl2010Brain}.

These data-driven boundaries align with established perceptual classifications~\cite{Kuhl2010Brain,Oller1980Emergence,Stark1980Stages}: 0--3~months matches reflexive vocalization and cooing~\cite{Stark1980Stages}; 4--5~months shows no acoustic boundaries, consistent with the highly variable vocal expansion~\cite{Oller1980Emergence} and vocal play~\cite{Stark1980Stages} phases; 6--8 and 11--14~month local peaks match canonical and variegated babbling~\cite{Oller1980Emergence,Stark1980Stages}; 18--24~months matches vocabulary expansion~\cite{Kuhl2010Brain}; and ${\sim}30$~months falls within the syntactic flourishing period~\cite{Kuhl2010Brain}. Notably, MAE features do not produce boundaries during high-variability vocal play but do detect the structured acoustic transitions at the onsets of reduplicated babbling and the context-variable vocabulary spurt; the first two distributional gaps in the boundary histogram clearly separate the pre-babbling, babbling, and vocabulary spurt stages. These convergences between data-driven acoustic boundaries and decades-old perceptual classifications suggest MAE features as a unified representational substrate for vocal development studies.

\subsection{Human vocal--brain alignment}
\label{sec:vocal_brain_alignment}

Brain development underlies vocal development~\cite{Juergens2002Neural,Ghazanfar2014evolution}. To relate brain and vocal developmental stages (Section~\ref{sec:affective_verbal_alignment}), we analyzed six vocalization-related brain circuits spanning the limbic (cortical and subcortical)~\cite{Ackermann2014Brain,Juergens2009neural,Nieder2020neurobiology}, motor~\cite{Ackermann2014Brain,Juergens2002Neural,Juergens2009neural,Nieder2020neurobiology}, and auditory--vocal integration pathways~\cite{Ackermann2014Brain,Juergens2009neural}, along with cerebellar~\cite{Juergens2009neural} and basal-ganglia~\cite{Juergens2009neural} feedback loops (details in Method section~\ref{sec:brain_circuits}). Our three analyses---across two independent datasets, with different brain measures and models---used continuous fitted growth curves rather than raw scans, inspired by prior work that defines developmental milestones from model-fitted curves~\cite{Bethlehem2022Brain}.

Our primary analysis used 117~longitudinal T1~scans from 52~human infants, an independent cohort, different from the families in our vocal recordings. Each infant had $\geq$2~scans before month~50 for individual growth modeling, spanning the first 50~postnatal months~\cite{Turesky2025Longitudinal} (Section~\ref{sec:human_t1}; Extended Data Fig.~\ref{efig:dev_mri}a). We fitted spline-based linear mixed models (LMMs; Method section~\ref{sec:lmm}) to derive monthly growth volumes for each vocalization-related circuit, then applied clustering to the 6-dimensional fitted monthly volume vectors across the first 50~months (Fig.~\ref{fig:dev_alignment}a), using the same clustering method and time windows as our vocal behavior analysis (Method section~\ref{sec:lmm_clustering}).

Two additional MRI analyses (Method section~\ref{sec:mri_additional}) covered the same window with the same hierarchical clustering. First, we clustered a 7-dimensional monthly vector combining volumetric, surface-based, and diffusion measures from 441~scans of 137~participants (reconstructed from the Fig.~2 growth curves of~\cite{Turesky2025Longitudinal}). Second, we clustered an 8-dimensional vector of monthly volume estimates (white matter, grey matter, subcortical grey matter, and ventricles; sex-stratified), reconstructed from open-source GAMLSS parameter estimates fitted to 123{,}984~scans across 101{,}457~participants~\cite{Bethlehem2022Brain}.

Across three MRI studies (Extended Data Fig.~\ref{efig:dev_mri}b--d), clustering identified two consistent boundaries (Fig.~\ref{fig:dev_alignment}a): the first around month~8 (range 6--10~months across studies) and the second around month~18 (range 18--19~months across studies). These brain structural boundaries largely aligned with the affective--verbal vocal boundaries identified from our family recordings (Fig.~\ref{fig:dev_alignment}a), particularly the babbling onset (${\sim}6$--8~months)~\cite{Oller1980Emergence,Stark1980Stages} and vocabulary spurt (${\sim}18$~months)~\cite{Kuhl2010Brain} transitions. Convergence across three MRI studies, using distinct neural measures (volumetric, surface-based, and diffusion) and sample sizes (52 to 101{,}457~participants), supports population-level brain--vocal developmental alignment in early childhood, without implying within-individual coupling or causation.

\section{Social co-adaptation}
\label{sec:coadaptation}

Vocal development is shaped by parent--infant interaction in both humans~\cite{Goldstein2008Social,Goldstein2003Social,GrosLouis2014Maternal} and marmosets~\cite{Takahashi2017Vocal,Takahashi2015developmental}, a process known as social shaping~\cite{Goldstein2003Social,GrosLouis2014Maternal}. Prior work showed this parent--infant vocal communication to be temporally contingent and parent-directed, but in laboratory visual-occlusion settings that mainly elicit phee contact calls~\cite{Takahashi2015developmental}.

We argue that in natural family interaction, across diverse vocalization types, parent--infant communication is not merely temporally contingent and unidirectional, but also vocally adaptive and bidirectional in both species. Our work addresses four gaps: (1) whether vocal adaptation occurs during turn-taking, beyond temporal contingency; (2) whether this adaptation constitutes bidirectional co-adaptation; (3) how it changes over development; (4) what factors are associated with it. Such communication occupies a behavioral state distinct from isolation: one in which individuals likely adjust their vocalizations to accommodate a partner during turn-taking, forming a foundation for vocal interaction.

\subsection{Bidirectional co-adaptation in both species}
\label{sec:coadaptation_bidirectional}

First, we tested whether vocal adaptation occurs for an identical vocal type (a marmoset call type or a Japanese mora) during contingent parent--infant turn-taking in both species. We compared contingent response and average baseline distances (Method section~\ref{sec:coadaptation_distance}): response distance is the Euclidean feature distance to the partner’s immediate reply containing the same vocal type, and baseline distance is the distance to the partner’s typical vocalization of that type, averaged within a behavioral time window (monthly for humans, weekly for marmosets, following convention~\cite{Amano2009Development,Uesaka2023Classification} of vocal behavioral studies; Method section~\ref{sec:coadaptation_distance}).

Adaptation is significant and bidirectional (infant-to-parent and parent-to-infant) in both species: response distance is significantly smaller than baseline distance (two-tailed paired $t$-test, Fig.~\ref{fig:dev_coadaptation}a) for the pooled families of 5~human and 6~marmoset infants in both directions, with the same tendency within individual families (Fig.~\ref{fig:dev_coadaptation}a; MAE t-SNE features, Euclidean distance). The bidirectional co-adaptation tendency is robust across t-SNE, PCA, and UMAP feature spaces under both Euclidean and cosine distances (Extended Data Fig.~\ref{efig:adaptation_additional}a; Method section~\ref{sec:coadaptation_feat_dist}).

Our adaptation test is conservative in that the null hypothesis is biased: when parent and infant vocalize independently (no adaptation) and contingent and non-contingent vocalizations share the same distribution, the response distance always exceeds the baseline distance, not merely matches it, by Jensen's inequality under the convex Euclidean distance (Method section~\ref{sec:jensen}).

To account for family and vocal-type structure, we fitted an LMM (R, \texttt{lme4}, REML): $\text{distance} \sim \text{condition} \times \text{direction} + \text{age} + (1 + \text{condition} \mid \text{infant}) + (1 \mid \text{vocal\_type})$, where condition is baseline vs.\ response and direction is infant-to-parent vs.\ parent-to-infant (Method section~\ref{sec:coadaptation_lmm}). Inference is at the infant level via cluster bootstrap (6 marmoset, 5 human clusters). The baseline-to-response decrease was significant in all four conditions (human $n = 64{,}822$; marmoset $n = 143{,}003$): human infant-to-parent $\beta = -12.8$ ($p < 0.0001$; 95\% CI $[-18.2, -6.0]$), human parent-to-infant $\beta = -5.1$ ($p = 0.004$; $[-8.6, -1.6]$), marmoset infant-to-parent $\beta = -16.2$ ($p = 0.048$; $[-31.8, -3.6]$), and marmoset parent-to-infant $\beta = -19.0$ ($p = 0.021$; $[-33.8, -6.4]$).

Baseline and response distances span a relatively narrow range across families, with two exceptions (Fig.~\ref{fig:dev_coadaptation}a): human family~2, whose large parent--infant distances are consistent with infant~2’s year abroad and a cross-gender father--daughter communication pair; and marmoset families~A and~D, whose few identified events ($n < 100$ vs.\ $n \geq 9{,}170$ in other families) arise from a caller-identification artifact (Method section~\ref{sec:speaker_identification}) and contribute negligibly to pooled estimates.

\subsection{Developmental dynamics of co-adaptation}
\label{sec:coadaptation_dynamic}

Next, we examine co-adaptation dynamics across developmental stages (humans: three stages split at months~8 and~18, Section~\ref{sec:parallel_stages}; marmosets: three stages split at days~20 and~50, Section~\ref{sec:marmoset3stages}). We measured adaptation strength as the paired Cohen's $d$ of baseline minus response distances, with 95\% bootstrap confidence intervals.

Fig.~\ref{fig:dev_coadaptation}b reveals three features of co-adaptation dynamics. First, co-adaptation is significant at every stage in both species (two-tailed paired $t$-test). Second, the two species show asymmetric social dynamics: in humans, infants adapt more strongly than parents; in marmosets, parents adapt more strongly than infants. Third, humans show two peaks in adaptation strength, around the babbling onset (${\sim}$months~6--8)~\cite{Oller1980Emergence,Stark1980Stages} and the vocabulary spurt (${\sim}$month~18)~\cite{Kuhl2010Brain} (Fig.~\ref{fig:dev_coadaptation}b for the three-stage split; Extended Data Fig.~\ref{efig:adaptation_additional} for stage splits at months~2, 8, 18, and~31), whereas marmosets show a single peak during early interaction.

\subsection{Covariation of infant adaptation with perceptual discriminability and communicative function}
\label{sec:coadaptation_tracking}

Finally, we investigated factors that covary with infant vocal adaptation strength: whether the ordering of adaptation strength corresponds to that of perceptual discriminability (humans) or communicative function (marmosets).

For humans, we mapped 299~mora types onto 9~distinctive features~\cite{Akamatsu1997Japanese} (Section~\ref{sec:distinctive_feature}) and compared each feature's adaptation strength against its earliest reported discriminable age from major studies (Fig.~\ref{fig:dev_coadaptation}c). Stops, semivowels, and nasals show the strongest adaptation and the earliest documented discrimination, with stop place contrasts discriminable by 4--5~days~\cite{Bertoncini1987Discrimination}, semivowel contrasts by 2~months~\cite{Jusczyk1978Perception}, and salient nasal contrasts by 4--5~months~\cite{Narayan2010interaction}. Back and front vowels show intermediate adaptation, discriminated by 4~months~\cite{SebastianGalles2009Developmental} and 6~months~\cite{Kuhl1992Linguistic}, respectively, consistent with the graded, quasi-categorical perception of vowels versus the sharply categorical perception of consonants~\cite{Iverson2000Perceptual,Kronrod2016unified}.

Fricatives show the weakest adaptation and the latest, most long-lasting perceptual development: discrimination is contrast-dependent and incomplete at 12~months~\cite{Eilers1977Developmental}, consistent with fricative discrimination requiring sufficient language exposure~\cite{Shin2018Development}. Cue sensitivity for fricatives remains subadult at age~3~\cite{Nittrouer1996Discriminability}, and categorical perception continues to sharpen from 6 to 12~years without reaching adult levels~\cite{Hazan2000development}. Because fricatives are also the latest-mastered in articulation, our data cannot dissociate perceptual from motoric contributions to this weak adaptation.

We treat ``earliest discriminable age’’ as an imperfect proxy: reported ages reflect not only biology but also research history, which features were studied first and most (e.g., stops, prioritized by early categorical-perception theory).
Because most cited studies used non-Japanese infants, we interpret this correspondence as a cross-linguistic developmental ordering rather than a Japanese-specific timeline. The central vowel (\begin{CJK}{UTF8}{min}あ\end{CJK}) and geminate closure (\begin{CJK}{UTF8}{min}っ\end{CJK}) may be more language-specific, and affricates lack a documented discriminable age in the infant literature.

For marmosets, infant vocal adaptation strength appears to track communicative function (Fig.~\ref{fig:dev_coadaptation}c). The phee contact call~\cite{Miller2006Sensory}, the primary long-distance signal, shows the strongest adaptation; the affiliative trill~\cite{Landman2020Close} and chirp~\cite{Agamaite2015quantitative} show intermediate adaptation; and the short peep and tsik~\cite{Agamaite2015quantitative}, sometimes associated with negative affect, show the weakest. We excluded the twitter call and other call types from this analysis due to few events and high variance.

We did not observe similar systematic orderings in adult adaptation (Extended Data Fig.~\ref{efig:adaptation_additional}), suggesting that these developmental gradients reflect infant-specific perceptual or communicative constraints.

\section{Discussion}
\label{sec:discussion}

Early vocal development in marmosets and humans is a stage-structured, socially coupled process: infants pass through organized developmental phases while continuously co-adapting their vocal behavior with caregivers.  This shared social-developmental architecture may represent a convergent solution associated with cooperative breeding: vocal exchange with multiple caregivers could favor flexible vocal adaptation between infant and caregivers. Human verbal development subsequently extends beyond this shared affective foundation.

Both species exhibit staged vocal development. Marmoset calls and human affective vocalizations both decline in number at later stages, while human verbal vocalizations rise and continue developing throughout the observation period (Extended Data Fig.~\ref{efig:decline}). The affective vocalizations that decline in both species are thought to depend on conserved limbic vocal circuits (underlying human affective and marmoset innate, arousal-related calls), while continuously developing human verbal vocalizations depend on motor vocal circuits with human-specific refinements in motor control~\cite{Nieder2020neurobiology}.
In humans, affective vocalizations emerge before verbal ones, and this vocal development coincides with the maturation of vocalization-related brain circuits at the population level (Section~\ref{sec:vocal_brain_alignment})---consistent with the proposal that brain development, together with affective capacity, enables spoken language~\cite{Locke1993childs}.

Social co-adaptation may influence vocal development. Infant-to-parent adaptation may reflect infant imitation, consistent with the proposal that vocal imitation is a mechanism contributing to early infant developmental change~\cite{Kuhl1996Infant}. Parent-to-infant adaptation may reflect maternal vocal imitation, which has been associated with verbal development: for human infants (3--8 months old) at high risk for developmental delays, contingent maternal imitation showed a vocal reinforcement effect~\cite{Pelaez2011Reinforcement}.  More broadly, reciprocal parental imitation may support language development in autistic children~\cite{Pelaez2018Infant}, where imitation-based interventions have shown benefits~\cite{Ingersoll2010Brief}.

The strength of infant vocal adaptation varies systematically: in humans, it tracks the perceptual discriminability of distinctive features across development~\cite{Bertoncini1987Discrimination,Hazan2000development,Kuhl1992Linguistic,Nittrouer1996Discriminability}; in marmosets, it tracks the communicative function of call types~\cite{Agamaite2015quantitative,Landman2020Close,Miller2006Sensory}. These two patterns suggest that vocal co-adaptation may not be a uniform social-interaction effect but rather a perception- and function-constrained developmental process.

Vocal development and social co-adaptation may thus be coupled: perceptual and functional development constrains infant adaptation, which in turn influences vocal development~\cite{Kuhl1996Infant,Pelaez2011Reinforcement}, embedding infant vocal development within parent--infant interaction.

Conserved limbic brain circuits~\cite{Nieder2020neurobiology} may bias infants toward affective vocalizations that elicit caregiver responses~\cite{Soltis2004signal}, especially during the early cry- and laughter-dominant stages. Vocal adaptation such as maternal contingent imitation is linked to more imitative returns~\cite{Pelaez2018Infant}. Both caregiver-eliciting affective vocalizations and contingent imitation are thought to reinforce social bonding~\cite{Soltis2004signal,Bowlby1969Attachment}, which has been proposed as a driver of convergent evolution of vocal behavior in humans and marmosets~\cite{Ghazanfar2014evolution}. Our cross-species staged development, co-adaptation, and human vocal--brain alignment provide developmental and behavioral evidence consistent with this proposed convergence. Whether this convergence reflects homologous neural circuitry, as further proposed~\cite{Ghazanfar2014evolution}, awaits comparative brain data from both species in early development.

Our study has several limitations. The sample is small (6~marmoset and 5~human infants with their families). The human affective and verbal data are unbalanced in volume. The Japanese-speaking families introduce a language bias. Brain--vocal alignment is established at the population level: the MRI cohorts and the vocal-recording families comprise different individuals, so we demonstrate that vocal and neural developmental stages coincide across populations rather than track within the same child, and our vocalization circuits are defined anatomically (aggregated Desikan--Killiany regions), not by functional localization. Our marmoset call-detection and caller-identification models are biased toward the training conditions, and the caller model cannot distinguish mother from father, pooling both as a single adult category.

Future work will pursue within-individual designs, including marmoset MRI from the same animals as the vocal recordings. Leveraging marmosets' well-developed genetic tools and disease models, we will also apply causal manipulations, such as genetic autism models and artificial-rearing paradigms, to study how genetic and social factors shape vocal development.

In summary, we show that staged vocal development and parent--infant co-adaptation are common to both marmosets and humans, with human vocal stages aligning with neural development. These cross-species traits suggest a broadly similar social-developmental pattern. Our cross-species, self-supervised model offers a comparative approach for studying how social interaction shapes vocal development, with potential application to models of atypical development such as autism.

\bibliography{sn-bibliography}

\begin{figure}[t]
  \centering
  \includegraphics[width=0.92\linewidth]{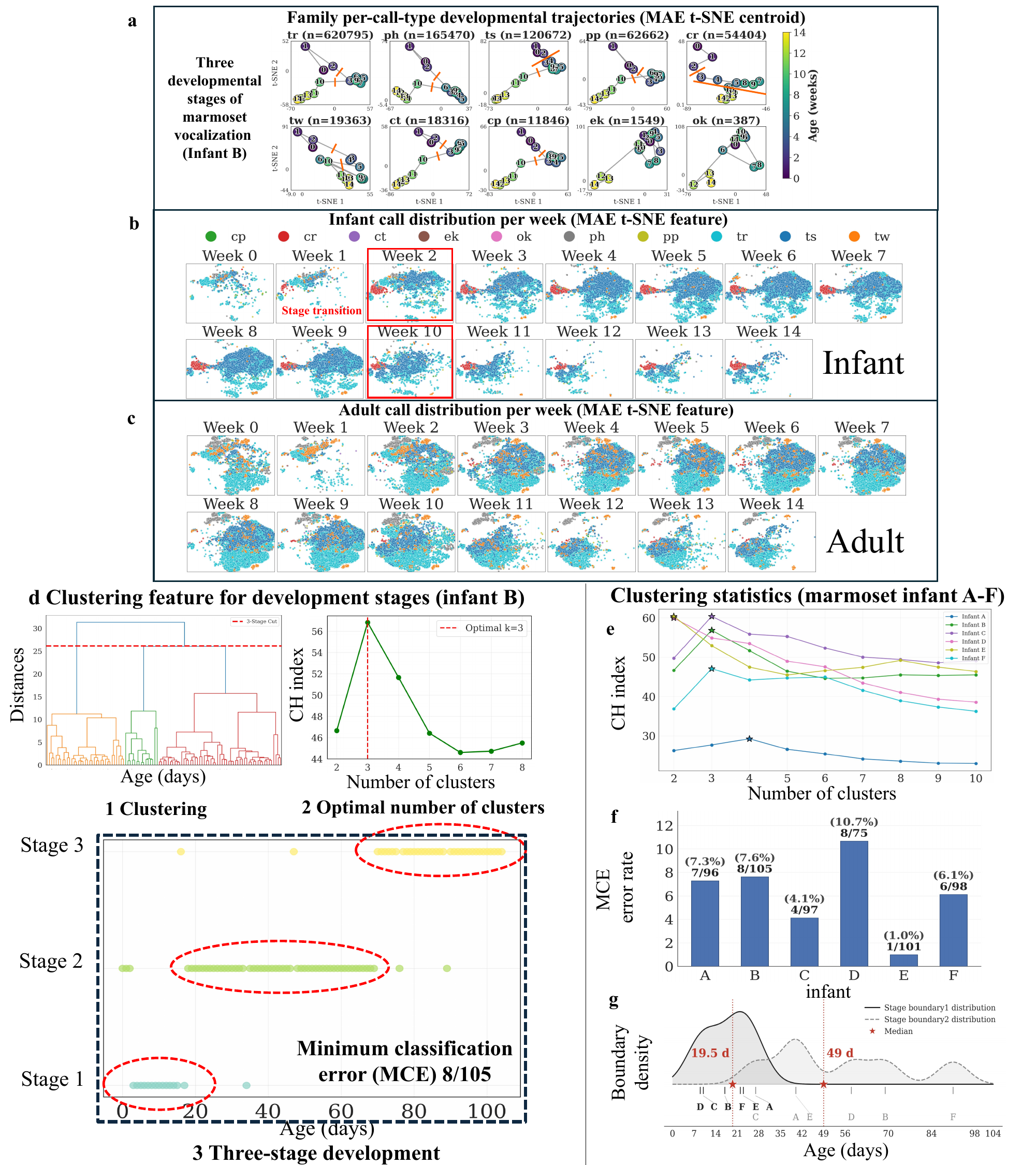}
   \caption{\small \textbf{Three stages of marmoset vocalization.} \textbf{a},~Developmental trajectory of MAE t-SNE feature centroids for each call type in infant~B's family. Each call type follows a roughly three-stage trajectory, except for the rarely produced ok and ek. Red lines mark stage boundaries. \textbf{b},~Infant MAE t-SNE feature distributions over weeks (infant~B, n = 253{,}233 calls). Red boxes mark transitional weeks between stages. \textbf{c},~Adult MAE t-SNE feature distributions over weeks (infant~B's parents, n = 822{,}231). Call abbreviations: tr, trill; ph, phee; ts, tsik; pp, peep; cr, cry; tw, twitter; ct, chatter; cp, chirp. \textbf{d},~Data-driven stage quantification (infant~B's family) in three steps: (1)~clustering days by daily behavior vectors (concatenated count ratios and MAE t-SNE features of call types); (2)~selecting the optimal cluster number at the maximum Calinski--Harabasz (CH) index (best separation); (3)~given the number of stages, finalizing stage boundaries by Minimum Classification Error (MCE). \textbf{e},~Stage quantification across six families (mean $\sim$849{,}235 calls, ${\sim}15.7$~h/day, $\sim$560 calls/h per family). CH indices decline beyond three stages in all but infant~A's family, owing to two single-day outliers (days~24 and~54; Extended Data Fig.~\ref{efig:dev_marmoset}). \textbf{f},~MCE error rates across families, ranging 1.0--10.7\% ($p < 0.001$ for each family by permutation test; infant~D died on day~78, with elevated MCE near the end of life). \textbf{g},~Distribution of first and second stage boundaries across the six families (kernel density estimates); boundary medians at days~19.5 and~49.}

  \label{fig:dev_marmoset}
\end{figure}

\begin{figure}[t]
  \centering
  \includegraphics[width=0.92\linewidth]{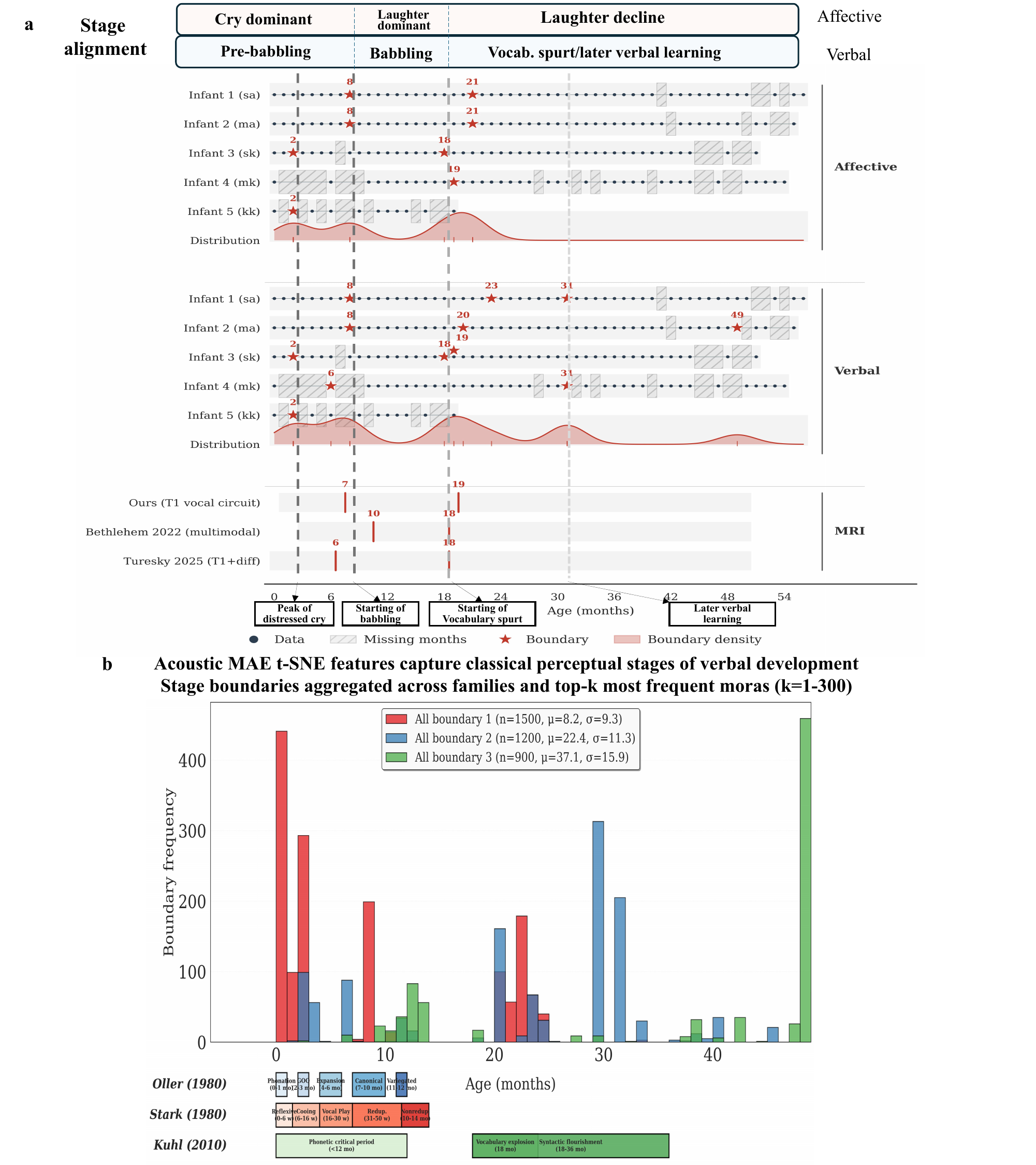}
  \caption{\fontsize{7.1}{8.4} \selectfont \textbf{Cross-modal stage alignment in human infants.} \textbf{a},~Stage alignment (grey dashed lines) across affective vocalization (red stars, top), verbal vocalization (red stars, middle), and MRI-derived brain circuits (red bars, bottom). Affective stages were derived by clustering monthly count-MAE behavior vectors (concatenated count ratios and MAE t-SNE features) of 9{,}031 affective vocalizations (cry, fussing, and laughter) using the same three-step quantification as for marmosets (MCE 0--19.2\%; $p \leq 0.001$ for infants~1--4 and $p \leq 0.05$ for infant~5 by permutation test; per-family details in Extended Data Fig.~\ref{efig:dev_human}a). Verbal stages were derived similarly from 629{,}515 infant moras (MCE 0--17.9\%; $p \leq 0.001$ for infants~1--4 and $p \leq 0.05$ for infant~5 by permutation test; per-infant details in Extended Data Fig.~\ref{efig:dev_human}b). MRI stages were derived from three analyses covering the first 50 postnatal months (roughly matching our vocal-behavior range): (1)~clustering on 6-dimensional spline-based linear mixed model (LMM) vocal-circuit volumes from 117~T1 scans of 52~participants with $\geq$2 scans before month~50 in an open-source dataset~\cite{Turesky2025Longitudinal}; (2)~clustering on 8-dimensional GAMLSS volumes (white matter, grey matter, subcortical grey matter, and ventricles; sex-stratified) from 123{,}984~scans of 101{,}457~participants~\cite{Bethlehem2022Brain}, extracted from published model parameters; (3)~clustering on 7-dimensional volumetric, surface-based, and diffusion measures from 441~scans of 137~participants~\cite{Turesky2025Longitudinal}, extracted from published growth curves via WebPlotDigitizer. Affective and verbal stages align at both the population level (boundary kernel density estimates, red distribution) and the individual level; vocal stages align around the MRI stage boundaries, which converge at months~6--10 (first boundary) and months~18--19 (second boundary). Filled circles indicate months with data; hatched grey boxes indicate missing months. \textbf{b},~Clustering on acoustic MAE t-SNE features alone from manually annotated spontaneous family recordings recovers the classical perceptually defined verbal developmental stages~\cite{Kuhl2010Brain,Oller1980Emergence,Stark1980Stages}. Stage boundary distributions are aggregated across 5~families and the top-$k$ most frequent moras ($k = 1$--$300$).}
  \label{fig:dev_alignment}
\end{figure}

\begin{figure}[t]
  \centering
  \includegraphics[width=0.85\linewidth]{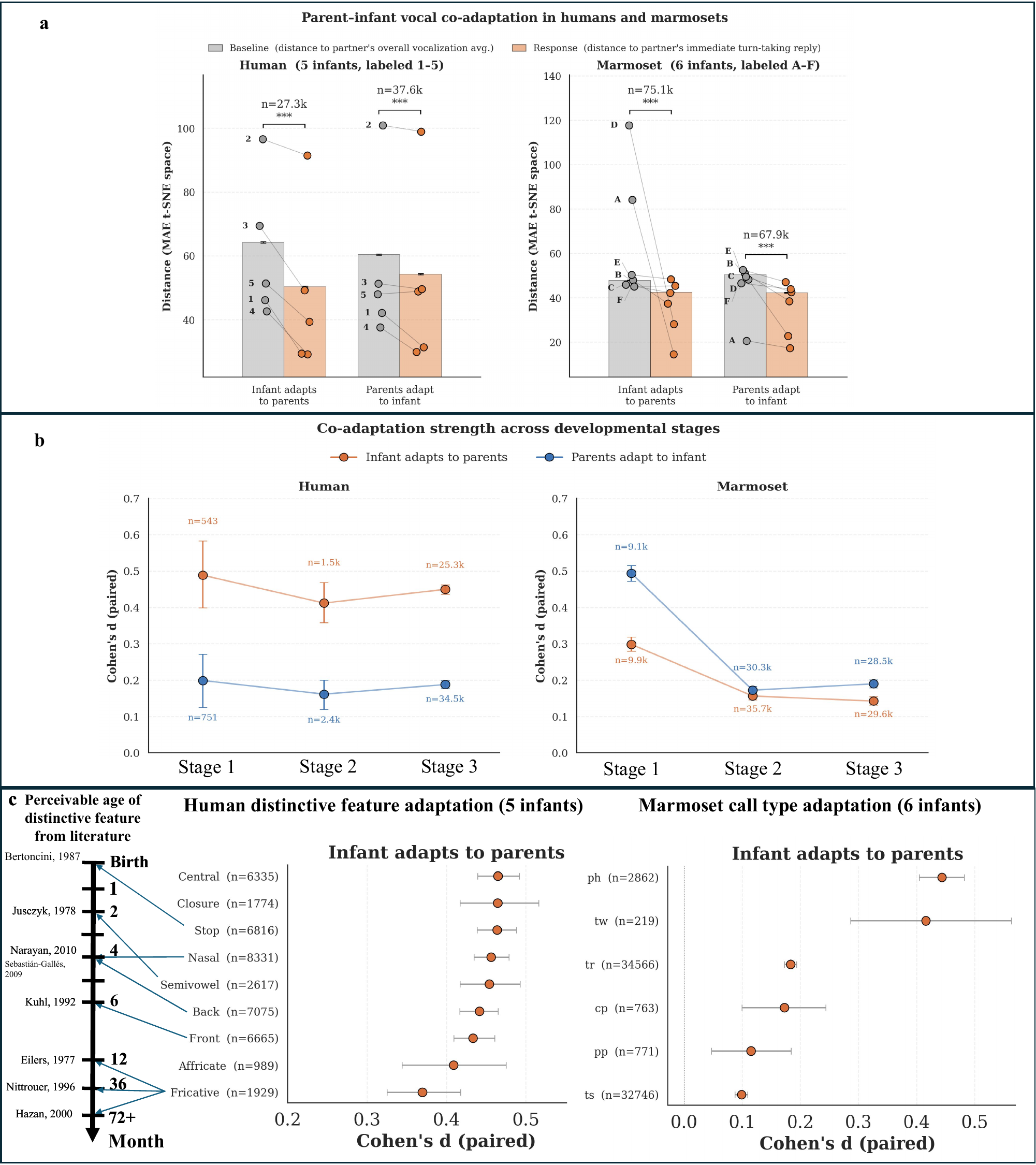}
  \caption{\fontsize{6.3}{8}\selectfont \textbf{Parent--infant vocal co-adaptation.} \textbf{a},~Bidirectional, cross-species, family-wise co-adaptation during contingent communication. 
We quantify acoustic co-adaptation by comparing contingent response and average baseline distances in MAE t-SNE feature space for each vocal type (a marmoset call type or a human mora): response distance (orange) is the Euclidean distance to the partner's immediate reply, and baseline distance (grey) is the distance to the partner's average vocalization (weekly for marmosets; monthly for humans). Co-adaptation in pooled families is significant (response~$<$~baseline; two-tailed paired $t$-tests, FDR-corrected, $p < 0.001$, error bars computed across turn-taking events; significant in infant-level LMM) in both directions (infant-to-parent, parent-to-infant) and both species. 
    Same tendency holds within individual families (decline tendency from baseline distance, grey dots, to response distance, orange dots; human families~1--5, marmoset~A--F). Human infant 2's higher distances likely reflect a year abroad in the US and father-daughter primary interaction; marmoset infants A and D show wider ranges due to fewer detected turn-taking events, a consequence of caller-identification model training overlap (Method section~\ref{sec:confound}).
\textbf{b},~Developmental dynamics of co-adaptation. We quantify co-adaptation strength across developmental stages as Cohen's $d$ (baseline~$-$~response; 95\% bootstrap CI) for three stages (marmosets, days~20/50; humans, months~8/18). Co-adaptation is significant at every stage (response~$<$~baseline; two-tailed paired $t$-tests, FDR-corrected; $p < 0.001$). The two species show asymmetric social dynamics: human infants adapt more than parents, marmoset parents more than infants. Human co-adaptation strength shows two peaks, at stages~1 and~3---around babbling (month 8) and vocabulary spurt (month 18) transitions (two peaks visible in finer 2/8/18/31-month division, Extended Data Fig.~\ref{efig:adaptation_additional}); marmosets, one early peak.
\textbf{c},~Infant adaptation strength tracks perceptual discriminability (humans) and communicative function (marmosets). Left bar shows the reported ages that distinctive features become discriminable. Humans: stops, semivowels, and nasals show the strongest adaptation with the earliest documented discrimination~\cite{Bertoncini1987Discrimination,Jusczyk1978Perception,Narayan2010interaction}. Back and front vowels show intermediate adaptation, discriminable within the first half-year~\cite{Kuhl1992Linguistic,SebastianGalles2009Developmental}. Fricatives show the weakest adaptation,  though confounded with late articulation, with the most protracted perceptual development~\cite{Eilers1977Developmental,Hazan2000development,Nittrouer1996Discriminability}. Central vowel (\begin{CJK}{UTF8}{min}あ\end{CJK}) and geminate closure (\begin{CJK}{UTF8}{min}っ\end{CJK}) are language-specific; affricates lack documented discriminability. Marmosets: infant vocal adaptation strength appears to track communicative function, in descending order: phee (contact call), affiliative trill and chirp, and sometimes negative peep and tsik (rare calls excluded owing to few events and high variance). }
  \label{fig:dev_coadaptation}
\end{figure}

\section{Method}
\label{sec:method}

\subsection{Marmoset family recordings}
Marmosets came from the breeding colony of the Research Resource Division, RIKEN Center for Brain Science. All procedures followed the guidelines of the RIKEN Institutional Animal Care Committee. We collected longitudinal full-day family recordings in sound-proof booths under identical recording settings (ZOOM H3-VR, 48kHz, 16bit). Each family comprised one captive-born infant living with its father and mother, without siblings. (1)~One infant and family (infant~Z; family~Z) was used for call annotation and for building the marmoset call segmentation and classification model. (2)~Six infants (3~male, 3~female; infants~A--F; families~A--F) across three booths were used to analyze developmental dynamics and social co-adaptation. Families~A--F correspond to b1\_f1, b2\_f1, b4\_f1, b1\_f2, b2\_f2, and b4\_f2, where b$[$booth$]$\_f$[$generation$]$ denotes the booth and generation assignment (e.g., b1\_f1 = first-generation infant with parents in booth~1); each booth housed the same parents across generations. (3)~Booth~3 contained only adults owing to an early infant death; this booth's sound-proof recordings served as isolated adult recordings for training the caller-identification model. Across all marmoset families, each day's recording (14--18~h) captures the full daily window of spontaneous vocal activity, with the silent night-time margins at both ends (marmosets are near-silent during sleep).

\subsection{Marmoset call annotation}
\label{sec:annotation}
We annotated marmoset calls from family~Z to train the call detection models. Our annotation scheme accommodates the variability of spontaneous and immature vocalizations for family communication and developmental studies. (1)~We annotated major call types covering those reported in marmoset call detection studies~\cite{Landman2020Close,Oikarinen2019Deep,Zhang2018Automatic,Uesaka2023Classification,Turesson2016Machine}: trill (tr), tsik (ts), cry (cr), peep (pp), phee (ph), chirp (cp), twitter (tw), chatter (ct), ok, ek, and see (se) (Extended Data Fig.~\ref{efig:data_example}). (2)~Highly variable calls were assigned to the closest type with a ``u-'' prefix marking uncertainty; all calls in the recordings were annotated. (3)~Because combined calls are inconsistently defined and corpus-dependent~\cite{Landman2020Close,Zhang2018Automatic,Agamaite2015quantitative}, we annotated subcalls individually rather than predefining fixed sets~\cite{Turesson2016Machine,Zhang2018Automatic} or merging variants (for example, merging infant pre-cry subcall variants into phee~\cite{Zhang2018Automatic}): a trill--cry sequence was labeled as two temporally contiguous intervals rather than a single composite label. This scheme captures more variation and allows the model to discriminate subtle differences in marmoset vocal behavior.

All annotations were completed in a single pass and subsequently reviewed by an independent annotator to ensure consistency and quality. Disagreements were resolved through additional rounds of discussion with neuroscience researchers.


\subsection{MAE models for marmoset vocalization}
\label{sec:mae_pretraining}
Our MAE-based marmoset analysis (Extended Data Fig.~\ref{efig:model}a) involves three steps: (1)~pretrain MAE models; (2)~evaluate them through a fine-tuned Transformer on marmoset call detection (segmentation and classification; annotated family~Z); (3)~extract MAE features with the best model and analyze marmoset vocal behavior from these features for every detected call in the longitudinal full-day recordings of families~A--F.

\subsubsection{Data preparation}
In MAE pretraining, all recordings were resampled to 48~kHz to accommodate marmoset high-frequency calls. Each linear spectral segment (extracted by torchaudio) spans 500~ms with $256 \times 257$ time--frequency bins, adapted from~\cite{Oikarinen2019Deep}, and was resized to $224 \times 224$; the single-channel spectrogram was replicated to three channels, normalized with ImageNet channel-wise statistics, and divided into $16 \times 16$ patches for standard MAE input.

\subsubsection{MAE pretraining setup}
We used the standard MAE architecture~\cite{He2022Masked}: 75\% of input spectral patches are randomly masked and reconstructed by a Transformer (12-layer encoder, 12~heads, 768~model dimension, 3{,}072~MLP dimension). MAE pretraining used AdamW with cosine decay (weight decay 0.05, 40~warmup epochs, 360~decay epochs, base learning rate $1.5 \times 10^{-4}$) for 400~training epochs at batch size~256.

We created three MAE variants to test whether general ImageNet images, despite differing dramatically from spectrograms, and additional marmoset spectrograms improve MAE features (Extended Data Fig.~\ref{efig:model}b):
\begin{enumerate}
  \item \textbf{call/6d}: 6~days of infant~B's family recordings (postnatal days~105--110, outside the 0--104 analysis window), without ImageNet.
  \item \textbf{img+call/6d}: the same 6~days, with ImageNet, initialized from the official ViT-MAE-base ImageNet-pretrained checkpoint~\cite{He2022Masked} (1{,}281{,}167 images).
  \item \textbf{img+call/48d}: 48~days (postnatal days~105--152; 398{,}530 vocal spectral segments from 639.63~h), with ImageNet.
\end{enumerate}

\subsection{Marmoset call segmentation and classification}
\label{sec:segmentation_classification}
We evaluated the MAE variants on marmoset call detection, which involves simultaneous segmentation and classification of long-duration audio to recover each call interval with its label. We reduced call detection to a spectral segment label prediction problem (top right, Extended Data Fig.~\ref{efig:model}a): using a 500-ms sliding window with a 50-ms shift over the long-duration audio spectrogram, we obtained a label for each consecutive 50-ms unit; merging consecutive identical labels yielded call intervals (labeled by call type) and non-call background intervals (labeled ``noise''). Each window label was smoothed by averaging the predicted probabilities of the 4~surrounding windows (2~left, 2~right)~\cite{Oikarinen2019Deep}.

\subsubsection{Data preparation}
We prepared data for call detection using recordings from annotated family~Z. We applied the same 500-ms, 50-ms-shift sliding window; each window's label was determined by whether its middle 50~ms overlapped an annotated call interval. We skipped the leading and trailing background regions and discarded four-fifths of noise-labeled segments~\cite{Oikarinen2019Deep}. Annotated data were split into training (8~days, 12.42~h, 10{,}300 annotated calls, 221{,}623 labeled segments), development (1~day, 1.55~h, 864~calls, 26{,}288 segments), and test sets (1~day, 1.55~h, 1{,}212~calls, 28{,}286 segments).

The model comparison below used this 10-day split (8/1/1 for train/dev/test). For the final deployed model, the MAE-based Transformer selected by that comparison, we expanded the training set to 16~days (24.85~h, 44{,}620 calls, 555{,}569 segments) for call detection across all family recordings (families~A--F).

\subsubsection{Detection model setup}
\label{sec:detection}
We compared DAS, CNN, Transformer, and MAE-based Transformer variants (Extended Data Fig.~\ref{efig:model}b) on marmoset call segmentation and classification using the training/development/test split described above. CNN and Transformer models were implemented in PyTorch to predict a label for each spectral segment (Extended Data Fig.~\ref{efig:model}a), with data augmentation by randomly roll-shifting each segment 1--5~pixels vertically and horizontally during training.

\begin{itemize}
  \item \textbf{DAS}~\cite{Steinfath2021Fast}: official marmoset settings (Table~4 of~\cite{Steinfath2021Fast}) with postprocessing (filling gaps $<$~5~ms, removing segments $<$~30~ms).
  \item \textbf{CNN}: a single-stream version of the two-stream marmoset call-detection architecture~\cite{Oikarinen2019Deep}: an initial max-pooling layer, four convolutional modules (each two identical convolutional layers followed by one max-pooling layer), a 1{,}024-dimensional linear layer, and a softmax layer. Batch size~25, learning rate~0.0003 with exponential decay~0.97, following~\cite{Oikarinen2019Deep}, for 25~epochs given rapid convergence.
  \item \textbf{Transformer}: implemented with 3, 6, and 12~layers; 6~layers consistently achieved the best F-score across label types on the development set.
  \item \textbf{MAE-based Transformer}: an MAE encoder (Section~\ref{sec:mae_pretraining}), a 768-dimensional linear layer, and a softmax layer, with the first 6~encoder layers frozen as feature extractors and the remaining 6~layers fine-tuned with the training set.
\end{itemize}

Transformers were trained with batch size~256 using AdamW with cosine decay (weight decay~0.3, 10~warmup epochs, 90~decay epochs, base learning rate~0.002 or 0.0001 for the final deployed model) for 100~epochs.

\subsubsection{MAE models evaluated by call detection}
\label{sec:mae_evaluation}
We evaluated MAE models through call detection comparison (Extended Data Fig.~\ref{efig:model}b) using classification accuracy and segmentation F-score, corresponding to the total accuracy and boundary F-score evaluation of~\cite{Oikarinen2019Deep,Wu2025Learning}.

\begin{enumerate}
  \item MAE features (from the frozen MAE layers) outperformed spectral features on both segmentation and classification (MAE-based Transformer vs.\ Transformer) with the 6-layer Transformer, lifting both metrics above CNN and DAS.
  \item The MAE model benefits from additional general images (call/6d vs.\ img+call/6d) and additional marmoset spectrograms (img+call/6d vs.\ img+call/48d), improving  MAE-based Transformers in both segmentation and classification.
  \item The MAE model is robust across different recording methods, environmental noise, model architectures, and additional downstream tasks. We used the pretrained img+call/48d MAE model to initialize a two-stream Transformer (initializing both streams with identical parameters; 6~layers frozen, 6~fine-tuned) for simultaneous segmentation, classification, and caller identification. We evaluated the two-stream Transformer model on an open-source, low-resource, noisy two-stream marmoset dataset~\cite{Landman2020Close}---recorded with neck-worn microphones and without sound-proof booths. MAE features from the frozen layers, pretrained on our dataset, improved all three tasks compared with direct spectral input~\cite{Wu2025Learning}.
  \item The MAE model is also robust to environmental noise in our target analysis recordings: the MAE-based Transformer largely eliminated persistent CNN phee-insertion errors---phee/noise confusions in family~C (booth~4), whose background noise differs from the family~Z training set (Extended Data Fig.~\ref{efig:model}c).
\end{enumerate}

\subsubsection{MAE models with cross-domain data}
Domain-general data yielded more robust and transferable features in our evaluations; our model incorporates highly general, cross-domain ImageNet images alongside sound spectrograms, whereas major human-speech models~\cite{Hsu2021Hubert} pretrain within the audio domain only. This is consistent with reports that adding environmental sounds and human speech to marmoset recordings improves marmoset vocal representations~\cite{Sarkar2023Can,Sarkar2024utility}; our model extends this beyond the audio domain.

\subsection{Marmoset caller identification}
\label{sec:speaker_identification}
We trained a caller-identification model on isolated recordings of adult parents (booth~3) and of an infant (booth~1, family~A), then applied it to family recordings containing both parents and infant (booths~1, 2, and~4; families~A--F).All recordings came from sound-proof booths under identical settings.

\subsubsection{Data preparation}

For the adult class, we used all calls detected in ${\sim}30$~days of booth~3 full-day parent recordings (postnatal days~5--35; adults only, following the infant's death on day~5). For the infant class, since truly isolated infant recordings under the same sound-proof settings were unavailable, we extracted calls from family~A's full-day recordings (postnatal days~0--157) falling within 1~s of a cry (measured between call midpoints). These infant calls are defined by temporal proximity to cries rather than by verified caller identity, which may bias the infant class toward calls in cry contexts.

We prepared training, development, and test sets with 80\%/10\%/10\% random splits: 177{,}968/22{,}246/22{,}246 infant calls (222{,}460 total) and 87{,}244/10{,}906/10{,}906 adult calls (109{,}056 total). Each labeled call was represented by its middle 500-ms segment.

\subsubsection{Identification model setup}

We fine-tuned the MAE-based Transformer with an MAE encoder (bottom 6~layers frozen with the pretrained ``img+call/48d'' weights (Section~\ref{sec:mae_pretraining}), remaining 6~layers fine-tuned using the training/development/test split described above), a 768-dimensional linear layer, and a softmax layer with adult and infant classes.

Transformer fine-tuning used AdamW with cosine decay (weight decay~0.3, 10~warmup epochs, 90~decay epochs, base learning rate~0.0001) for 15~training epochs at batch size~256. We observed over 99\% accuracy on the development set within 15~epochs and stopped training after accuracy plateaued. However, because caller class and booth are confounded in training (infant in booth~1; adults in booth~3), this accuracy may reflect booth-background discrimination rather than caller identity. We probe this next by applying the model to family recordings where infant and adults (mother and father) share a booth (booths~1, 2, and~4), examining how the training--testing background mismatch affects identification.

\subsubsection{Booth-background confound analysis}
\label{sec:confound}

Caller-identification models trained on isolated recordings are sensitive to background acoustics. Since isolated infant sound-proof recordings were unavailable, we attempted to combine open-source infant marmoset recordings (InfantMarmosetsVox)~\cite{Sarkar2023Can}, recorded in a different recording setting, with our parent recordings. This approach failed: no infant class was identified in family~B, as the model learned background acoustics rather than caller identity.

Using identical sound-proof booths and recording settings mitigates but does not eliminate this confound. Our setting (adults in booth~3; infant in booth~1, family~A) yielded adult/infant call ratios of 1.69--3.91 for families~B, C, E, and~F (booths~2 and~4; adults = mother and father), but collapsed to near zero for family~A and~D (booth~1), indicating a booth-overlap confound.

Consequently, the caller-identification model detected only the acoustically dominant turn-taking events in families~A and~D, yielding far fewer events ($n \leq 125$) than other families ($n \geq 9{,}170$ per family). We retained these events for completeness, though their small counts make them negligible in pooled estimates. Developmental analyses used family-level rather than infant-level data for these families, since caller identification is unreliable in booth~1; infant- and family-level stages are closely consistent where both are available (infant~B, the most complete dataset; Fig.~\ref{fig:dev_marmoset}a,b).

\textbf{Validation of caller identification}: Human listeners cannot reliably distinguish marmoset infant from parental calls mixed in our booth recordings, so we validated caller identification in two ways. For infant calls, we applied the classifier to InfantMarmosetsVox~\cite{Sarkar2023Can}, an independent dataset of isolated infant recordings. The classifier assigned 98.4\% to infants (per animal, 95.6--100\%) of 41{,}924 calls. Most errors were phees (90\% of misassignments; 2.1\% of all phees). These results were obtained after merging twitter subsegments $\leq$0.5~s apart into single calls and removing ``noise'' and ``sil'' segments from the 72{,}921 annotated vocalizations. For parent calls, in booths~2 and~4 that were not in the training set of caller identification, adults outnumbered infants in the first weeks (adult/infant ratio of 7.08), consistent with infants being mostly carried and vocalizing little; the majority of early calls are thus parental.

\subsection{Stage quantification of marmoset vocalization}
\label{sec:stage_quantification}
We quantified developmental stages from daily vocal behavior vectors. We constructed each daily behavior vector by concatenating two complementary representations---count ratios (occurrence frequency) and MAE t-SNE features (acoustic structure)---capturing both how often each call type occurs and how it is acoustically realized. Fig.~\ref{fig:dev_marmoset}d illustrates our data-driven stage quantification (infant~B's family) in three steps: (1)~group days with similar vocal behavior using hierarchical clustering on daily behavior vectors; (2)~select the optimal cluster number by the maximum CH index, which measures cluster separation relative to within-cluster variance; (3)~given the number of stages, determine the stage boundaries that achieve MCE.

The two components of a behavior vector are complementary. The count component alone can conflate the early-emergence and later-decline stages, since both involve fewer calls with a more uniform count distribution, and clustering involves no temporal ordering. MAE components, by contrast, capture largely irreversible acoustic changes, sharpening the distinction between the early and later stages. Combining both stabilizes stage quantification.

\subsubsection{Call detection}

We extracted MAE features for marmoset vocalizations from families~A--F. Calls were detected with the MAE-based Transformer model (Section~\ref{sec:segmentation_classification}, pretrained with ``img+call/48d'' and fine-tuned on a 16-day, 24.85-hour annotated training set). We discarded detected calls longer than 3~s and obtained 5{,}095{,}407 calls across six marmoset families (postnatal days~0--104).

\subsubsection{MAE t-SNE feature}
\label{sec:mae_tsne}
We extracted MAE features for each detected call by feeding a 500-ms contextual spectral segment (centered at the call) into the pretrained MAE encoder (Section~\ref{sec:mae_pretraining}, ``img+call/48d'' MAE model) to obtain a 768-dimensional feature vector. For each family, we computed MAE t-SNE features using scikit-learn: MAE features were normalized to zero mean and unit variance with StandardScaler, reduced to 50~dimensions with PCA, and embedded into 2~dimensions with t-SNE (perplexity~30 with 1{,}000~iterations). On rerunning, daily t-SNE embeddings differed only by global reflection or rotation, with minor local variation on a few days; stage boundaries and MCE error rates were unchanged for each family.

\subsubsection{Behavior vector}

The daily behavior vector (Section~\ref{sec:marmoset3stages}) comprises count-ratio and MAE t-SNE components for the top-$N$ most frequent call types. We merged uncertain calls with their corresponding types (Section~\ref{sec:annotation}; e.g., u-tr merged with tr). We used the 5~most frequent call types (consistently trill, tsik, phee, cry, and peep across all families), since a large count gap separates the 5th and 6th most frequent types (Extended Data Fig.~\ref{efig:decline}). For each day, we computed the count ratio of each call type and the average MAE t-SNE feature of each call type, concatenating them to form the daily behavior vector.

\subsubsection{Clustering}

We quantified developmental stages using hierarchical clustering (Section~\ref{sec:marmoset3stages}). Using scikit-learn, we normalized daily behavior vectors with StandardScaler, performed agglomerative clustering (Ward linkage, Euclidean metric), and computed CH scores (\texttt{calinski\_harabasz\_score}). Final stage boundaries were selected by brute-force search over all possible boundary sets to minimize classification error (MCE).

\subsubsection{Permutation test for staged development}
\label{sec:permutation}
We tested whether the staged development could be a chance artifact using a permutation test. We shuffled the mapping between behavior vectors and their ages, recomputed the optimal stage boundaries (MCE) on the shuffled labels, and repeated this $N$~times per family ($N = 1{,}000$).
$$p = \frac{\#\{\text{MCE}_{\text{null}} \leq \text{MCE}_{\text{obs}}\} + 1}{N + 1},$$
where $\text{MCE}_{\text{null}}$ is the MCE after shuffling and $\text{MCE}_{\text{obs}}$ is the observed MCE before shuffling. We applied the same test to marmoset, human affective, and human verbal stages.

\subsection{Human family recordings}
\label{sec:human_recordings}
We used longitudinal Japanese family recordings from the dataset~\cite{Amano2009Development} containing five infants (infants~1--5; families~1--5) with utterance annotations. Infants~1--5 correspond to sa, ma, sk, mk, and kk in the original dataset, where sa and ma are sisters, sk and mk are brother and sister, and kk is a boy. Infant~2 spent one year in the United States. Annotations include katakana utterance transcriptions and non-verbal unit labels (the three most frequent being cry, fussing, and laughter).

The longitudinal Japanese family recordings captured spontaneous interactions, primarily at home, without prescribed tasks. Activities included indoor toy play, meals, shared picture-book reading and other daily routines, such as washing, preparing for naps and changing clothes~\cite{Inui2003Study}. As described in the corpus documentation~\cite{Amano2009Development}, recordings were made using a Sony TCD-D10 digital audio recorder and a Sony ECM-959 stereo microphone, held by a parent or mounted on a stand.

\subsubsection{Dataset processing}

The original  dataset~\cite{Amano2009Development} contains long-duration tape recordings and extracted utterance audio with katakana annotations; some utterances lack recoverable timestamps on the original tapes. We used all utterances whose timestamps could be recovered, since MAE feature extraction requires the natural audio context around each utterance and co-adaptation analysis requires the temporal relations between utterances.

\subsubsection{Forced alignment}
\label{sec:forced_alignment}
We obtained timestamps for the analyzed units---affective cry, fussing, and laughter, and verbal moras---by forced alignment on the utterance annotations. Each katakana utterance was segmented into discrete moras with OpenJTalk. Timestamps of verbal and non-verbal units were obtained by standard Kaldi~\cite{Povey2011Kaldi} forced alignment (Monophone, triphone, LDA+MLLT, and SAT models) across the pooled five families. We obtained alignment of all annotated vocalizations by setting the minimum feature-extraction segment length to 1~ms for short utterances and assigning each mora a uniform interval within the utterance on Kaldi forced alignment failures (0.0346\% of utterances). Within each utterance, we normalized the first mora's start to the annotated utterance start and the last mora's end to the utterance end, distributing any gap equally between adjacent mora intervals.

\subsection{MAE model for human vocalization}
\label{sec:human_mae}
We used the identical MAE architecture and training setup as for marmosets (Section~\ref{sec:mae_pretraining}), applied to aligned human verbal moras and non-verbal units. We extracted linear spectral segments spanning 500~ms with $256 \times 257$ time--frequency bins from human recordings (16~kHz), with each segment centered on the verbal or non-verbal unit. The MAE model, initialized from ImageNet, was trained on infant~1 (excluding the last two months); the development and test sets used the second-to-last and last months of infants~1--5, respectively. We used the training set of infant 1 to gain enough data for MAE pretraining; MAE is trained by self-supervised spectral reconstruction; it learns acoustic structure with no developmental-stage labels and no infant-identity supervision.  All developmental and co-adaptation analyses on infants~1--5 excluded the last two months (reserved for development and test) and comprise 9{,}031 affective vocalizations and 629{,}515 verbal moras (statistics in Extended Data Table~\ref{etab:data_stat}).

\subsection{Stage quantification of human vocalization}
\label{sec:human_stage}
We compared human family affective stages with marmoset family stages. The affective vocalizations are crying, fussing, and laughter. Crying and fussing come from the infant; laughter comes mainly from the infant, with occasional parental laughter in later stages. We further tested on the manually annotated infant affective vocalizations; infant-level analysis recovered all family-level boundaries (families~1--5), except family~1's first boundary that shifted from month~8 to~16, within the major boundary cluster around month~18 (Fig.~\ref{fig:dev_alignment}a). Clustering occasionally shifts a boundary between major boundary clusters (Extended Data Fig.~\ref{efig:topn}). All verbal developmental analyses used infant-only data. Verbal stages were computed from the top-12 most frequent moras (see count coverage on Extended Data Fig.~\ref{efig:decline}a); Extended Data Fig.~\ref{efig:topn} shows the top-$k$ sensitivity analysis ($k = 1$--$300$), with boundary distributions consistently concentrated on a few candidates per family.

\subsection{Human T1-weighted MRI scans}
\label{sec:human_t1}
We used an open-source longitudinal MRI dataset~\cite{Turesky2025Longitudinal} comprising the New England and Calgary cohorts: 117~T1-weighted scans from 52~infant participants, each with at least two scans before month~50 (Extended Data Fig.~\ref{efig:dev_mri}a).

\subsection{Stage quantification on vocal circuit volumes}
\subsubsection{Six vocal circuits}
\label{sec:brain_circuits}
We extracted volumes of six vocal circuits with FreeSurfer v8.1.0~\cite{Fischl2012FreeSurfer}, using \texttt{infant\_recon\_all} for scans $\leq$ 50~months~\cite{Turesky2025Longitudinal}.

Volumes from the Desikan--Killiany cortical parcellation and the FreeSurfer subcortical segmentation (\texttt{aseg}) were aggregated into six vocalization-related composites, following~\cite{Ackermann2014Brain,Juergens2002Neural,Juergens2009neural,Nieder2020neurobiology}: (1)~vocal motor---pars opercularis and pars triangularis (Broca's area and its right homolog), precentral (M1), superior frontal (containing the SMA), caudal middle frontal (premotor), and supramarginal gyrus; (2)~cerebellum; (3)~subcortical limbic---amygdala, nucleus accumbens, thalamus, ventral diencephalon (approximating the hypothalamus), and brainstem (a proxy for the PAG, nucleus ambiguus, and reticular formation, which FreeSurfer does not segment individually); (4)~cortical limbic---anterior cingulate cortex (ACC) and medial orbitofrontal cortex; (5)~auditory---transverse temporal (Heschl's gyrus/A1), superior temporal gyrus (STG), banks of the superior temporal sulcus (STS), middle temporal cortex, and insula; (6)~basal ganglia---caudate, putamen, and pallidum. All regions were included bilaterally. 

\subsubsection{LMM model}
\label{sec:lmm}
We fitted a linear mixed-effects model (LMM; \texttt{lme4} in R) per circuit, with fixed effects of a natural cubic spline of age, sex, and dataset (Calgary vs.\ New England), and participant-specific random intercepts and random slopes for age: \texttt{volume $\sim$ ns(age, df=3) + sex + dataset + (1 + age | ID)}, fit by REML. The random-slope model converged for all six circuits (no random-intercept-only fallback was required). Analysis used participants with $\geq$ 2 scans before month~50 (52 participants, 117 scans).

\subsubsection{Clustering on LMM-fitted volumes}
\label{sec:lmm_clustering}
For clustering, we evaluated each circuit's spline-based LMM fixed effects (\texttt{volume $\sim$ ns(age, df=3) + sex + dataset}), fit on scans acquired before month~50 (Section~\ref{sec:lmm}), marginalizing over sex and dataset (weighted 0.5/0.5 each), to obtain fitted population-average growth curves (Extended Data Fig.~\ref{efig:dev_mri}a) not specific to cohorts or sexes. The resulting 6-dimensional monthly volume vectors over months~1 to~50 were standardized with StandardScaler and submitted to agglomerative clustering (Ward linkage, Euclidean metric; Extended Data Fig.~\ref{efig:dev_mri}b). Because vocal circuits grow at different rates, the clustering captures the changing ratios among functional circuits to determine stage boundaries, rather than the shape of any single circuit's curve.

In addition to these LMM-fitted curves, we clustered monthly GAMLSS volumes from an independent dataset (Section~\ref{sec:mri_additional}). Following~\cite{Bethlehem2022Brain}, developmental stages are defined on population growth curves rather than individual scans.

\subsection{Stage quantification on two additional MRI studies}
\label{sec:mri_additional}
Two additional MRI analyses (Section~\ref{sec:vocal_brain_alignment}; Fig.~\ref{fig:dev_alignment}; Extended Data Fig.~\ref{efig:dev_mri}): 7-dimensional monthly volumetric, surface-based, and diffusion measures extracted from published growth curves via WebPlotDigitizer (Fig.~2 in~\cite{Turesky2025Longitudinal}) and 8-dimensional monthly GAMLSS volumes extracted from published model parameters (Fig.~1c in~\cite{Bethlehem2022Brain}), applied the same StandardScaler and agglomerative clustering pipeline to their respective feature vector.

\subsection{Social co-adaptation distance}
\label{sec:coadaptation_distance}
We examine co-adaptation (Section~\ref{sec:coadaptation_bidirectional}) by testing whether the contingent response distance is smaller than the typical baseline distance between parent and infant for the same vocal type. Response distance is the Euclidean feature distance to the partner’s immediate reply; baseline distance is the distance to the partner’s average vocalization of that type within a developmental window: monthly for humans and weekly for marmosets.

We chose the window to balance two constraints. It should be long enough to robustly sample typical behavior (especially for rare vocal types) and to avoid contamination from short-term adaptation around the exchange itself, which a very short baseline would capture. It must be short enough that behavior is approximately developmentally stable within it. Monthly (human) and weekly (marmoset) windows are the conventional developmental units in vocal-behavior studies of each species~\cite{Amano2009Development,Uesaka2023Classification}, satisfying both.

Extended Data Fig.~\ref{efig:adaptation_additional}b shows the baseline at different time scales: humans (session and month) and marmosets (1~h, 6~h, day, and week), where the median session length is about 15~min. Co-adaptation strength (baseline $-$ response) is positive across all tested baseline time scales with all controls; the conventional windows give the fullest estimate. The co-adaptation effect increases with longer baseline windows, as shorter windows may capture short-term adaptation and underestimate the co-adaptation signal, whereas monthly and weekly windows, the conventional developmental units, remain short enough to preserve developmental stability.

We control the average baseline by time and sex. The baseline window is chosen short enough that within-window recording conditions are stable. For humans we use monthly averages: recordings are roughly 1–2 h per month (Extended Data Table~\ref{etab:data_stat}) and binned by infant month, so each monthly baseline aggregates within short sessions. For marmosets we use weekly averages: recordings come from soundproof boxes with relatively constant background noise (e.g., fan noise), giving stable conditions across the week.
For humans, we compute baselines per parent (the mother's average when the partner is the mother, the father's when the partner is the father); for marmosets, we pool both parents, as our caller-identification model cannot distinguish the two parents owing to data constraints (Section~\ref{sec:speaker_identification}). We average over all partner vocalizations of the vocal type---contingent and non-contingent---which makes the test more conservative than excluding contingent ones.

For humans, we measure co-adaptation at the utterance level for each mora type occurring on both sides. When identical moras recur within an utterance, we average their MAE t-SNE features into a single utterance-level representation. We treat two utterances as contingent if the gap between one's end and the next's start is under 1~s: early-development infants respond in roughly 1~s~\cite{Nguyen2022systematic}, consistent with our data.

For marmosets, we measure co-adaptation at the call level. We treat two calls as contingent if the gap between one's end and the next's start is under 1~s. In close-range communication, adult marmoset call intervals peak below 1~s, with a mean trill latency (the most frequent call type) of 629~ms~\cite{Landman2020Close}, consistent with our data. Our marmosets, housed in family cages, are closer to the close-range context---where trill is most frequent (Extended Data Fig.~\ref{efig:decline}a)---than to the long-distance phee-elicitation paradigm used in laboratory settings~\cite{Takahashi2015developmental}, where phee is most frequent.

\subsection{A conservative adaptation test}
\label{sec:jensen}

Our test is conservative because, absent adaptation, the null hypothesis already favors response distance exceeding baseline distance. Assume that parent and infant vocalize independently (no adaptation) and that the contingent partner's replies follow the same distribution as the partner's vocalizations within the baseline window (weekly for marmosets, monthly for humans).

Let $X$ and $Y$ denote parent and infant vocalization features: independent $n$-dimensional random vectors with $E\|X\|, E\|Y\| < \infty$. By Jensen's inequality applied to the convex Euclidean norm (see derivation in the next paragraph),
$$E\|X - Y\| \;\geq\; E\|X - E(Y)\|,$$
where $\|X - Y\|$ is the contingent response distance and $\|X - E(Y)\|$ is the baseline distance to the partner's mean vocalization. Under the shared-distribution assumption, $E(Y)$ equals the baseline mean. Without adaptation, response distance is expected to exceed baseline distance, and observing response~$<$~baseline constitutes evidence against the null.

For fixed $x$, the mapping $y \mapsto \|x - y\|$ is convex in the Euclidean norm, so
$$E\big[\|x - Y\| \mid X = x\big] \;\geq\; \big\|x - E[Y \mid X = x]\big\|$$
by Jensen's inequality applied to the convex function $y \mapsto \|x - y\|$ under the conditional expectation $E[\,\cdot \mid X = x]$. Taking $E_X$ over both sides and using independence to remove the conditioning on $x$ yields $E\|X - Y\| \geq E\|X - E(Y)\|$, with equality only in degenerate cases (e.g., $Y$ almost surely constant), which do not hold for our features.

\subsection{Co-adaptation across t-SNE, PCA, and UMAP feature spaces with Euclidean and cosine distances}
\label{sec:coadaptation_feat_dist}

We conducted a sensitivity analysis of co-adaptation across feature representations and distance metrics. We reduced the MAE features to 2~dimensions using PCA and replaced the t-SNE with UMAP transformation. Besides Euclidean distance, we used cosine distance ($1 - \text{cosine similarity}$). Extended Data Fig.~\ref{efig:adaptation_additional}a shows that bidirectional co-adaptation largely holds for t-SNE, PCA, and UMAP features in pooled human and marmoset families under both Euclidean and cosine distances, except for weaker human parent-to-infant adaptation in the PCA feature space under Euclidean distance. Human parents may use louder, pitch-exaggerated infant-directed speech rather than merely converging toward the infant's vocal units.

The MAE t-SNE space may also capture more perceptually relevant structure. We validated that it aligns with human perceptual structure---independently recovering the perceptually defined developmental stages (Fig.~\ref{fig:dev_alignment}b) and the discriminability ordering (Fig.~\ref{fig:dev_coadaptation}c), both matching external literature to which the embedding had no access. The MAE t-SNE features are also robust across families, independent per-family t-SNE transforms recover both the developmental stages (Fig.~\ref{fig:dev_alignment}a) and the bidirectional co-adaptation (Fig.~\ref{fig:dev_coadaptation}a).

\subsection{Co-adaptation linear mixed model}
\label{sec:coadaptation_lmm}

To test the baseline-to-response decrease while accounting for family and vocal-type structure, we fitted a linear mixed-effects model per species (R, \texttt{lme4}, REML):
$$\text{distance} \sim \text{condition} \times \text{direction} + \text{age} + (1 + \text{condition} \mid \text{infant}) + (1 \mid \text{vocal\_type}),$$
where condition is baseline vs.\ response and direction is infant-to-parent vs.\ parent-to-infant. Vocal types with fewer than 5~events were excluded ($<$1\% of human events; none for marmosets).

We computed two-sided $p$-values by Wald $z$-tests of the LMM contrasts and 95\% confidence intervals by cluster bootstrap, resampling infants (with their families) with replacement over 500~replicates,
so that inference is at the infant level (6~marmoset and 5~human clusters) rather than the event level. The full random-slope model converged in 404/500 (human) and 469/500 (marmoset) replicates; the remaining replicates used a random-intercept-only fallback. CIs were computed across all 500~replicates.

We assessed the robustness of the co-adaptation effect to sibling and shared-parent structure. To account for siblings (human infants~1--2 and~3--4 are sibling pairs; marmoset infants sharing a booth share parents), we extended the model with parent-group random effects, nesting infants within parent groups: $\text{distance} \sim \text{condition} \times \text{direction} + \text{age} + (1 + \text{condition} \mid \text{parents}) + (1 + \text{condition} \mid \text{infant}) + (1 \mid \text{vocal\_type})$. With only three parent groups per species, this model yielded singular fits in both species, so we fitted a fallback model with a parent-group random intercept only: $\text{distance} \sim \text{condition} \times \text{direction} + \text{age} + (1 \mid \text{parents}) + (1 + \text{condition} \mid \text{infant}) + (1 \mid \text{vocal\_type})$. In marmosets, the parent-group variance of this model was close to zero, so it was effectively equivalent to the original model. The decrease remained significant in all four conditions: human infant-to-parent $\beta = -12.8$ ($p < 0.0001$), human parent-to-infant $\beta = -5.1$ ($p = 0.005$), marmoset infant-to-parent $\beta = -16.2$ ($p = 0.048$), and marmoset parent-to-infant $\beta = -19.0$ ($p = 0.021$).

We further assessed the robustness of the co-adaptation effect with four controls, applied separately and in combination: (i)~only the 12 (human) or 8 (marmoset) most frequent vocal types; (ii)~at least three vocalizations in the baseline; (iii)~no shared audio: events whose initiator and response segments were centered $<$0.5~s (or $<$1~s) apart were removed, and partner vocalizations within this interval of the initiator were excluded from the baseline; (iv)~the response excluded from its own baseline. Each condition was tested with the linear mixed model. All individual and combined controls remained significant (Extended Data Fig.~\ref{efig:adaptation_additional}c).

\subsection{Distinctive feature design}
\label{sec:distinctive_feature}
We used a pronunciation dictionary for Japanese verbal vocalizations mapping 299~moras (transcribed by OpenJTalk, Section~\ref{sec:forced_alignment}) to 49~phonemes (transcription units). The dictionary manually extends the Kaldi CSJ pronunciation dictionary~\cite{Povey2011Kaldi} with additional moras unique to the five annotated human families (e.g., mapping \begin{CJK}{UTF8}{min}デャ\end{CJK} to \texttt{dy a}). Following~\cite{Akamatsu1997Japanese} (adapted and simplified), we grouped the phonemes into distinctive features: 12~stops (p, t, k, b, d, g, py, ty, ky, by, dy, gy), 3~affricates (ch, ts, j), 7~fricatives (f, h, s, sh, z, hy, fy), 6~nasals (m, n, N, N:, my, ny), 4~semivowels (w, y, r, ry), 13~vowels---5~front (i, i:, e, e:, e::), 3~central (a, a:, a::), and 5~back (o, o:, o::, u, u:)---2~closure markers (q, q:), and 2~special markers (te of \begin{CJK}{UTF8}{min}テェ\end{CJK}, and :), where q denotes a geminate-consonant marker (sokuon), N a moraic nasal, and : vowel length.

We regrouped the response and baseline distances from mora groups into distinctive-feature groups: each mora is converted to its constituent phonemes via the pronunciation dictionary, and each phoneme is mapped to its distinctive feature. For example, a segment pair for the mora ``fyu'' carries the features fricative and back, so its response and baseline distances are added to both the fricative and back feature groups. Because each 500-ms MAE segment captures coarticulatory context from neighboring phonemes in continuous speech, a segment's features reflect multiple distinctive features; we therefore attribute its distance to each.

We simplified 299~moras into 9~distinctive features to cover all annotated vocal interactions across pooled human families; for marmosets, we used the six most frequent call types with more than 100~turn-taking events across pooled families and excluded cry, since parents are assumed less likely to reply to an infant cry with a cry.

\subsection{Reporting summary}
Further information on research design is available in the Nature Portfolio Reporting Summary linked to this article.

\section{Data availability}
All marmoset recordings and annotations will be available in a public repository upon publication.
Here is an example family recording and its call annotations
(\href{https://huggingface.co/wubin7416850/marmoset-human-vocal-development/blob/main/model/marmoset_segmentation_classification/test/wav/jay_balanced.wav}{recording},
\href{https://huggingface.co/wubin7416850/marmoset-human-vocal-development/blob/main/model/marmoset_segmentation_classification/test/annotated/jay_balanced.txt}{annotations}).
The Japanese infant recordings are available for a fee under a research licence from the
\href{https://research.nii.ac.jp/src/en/INFANT.html}{NTT Infant Speech Database}.
The New England and Calgary MRI datasets are available from
\href{https://openneuro.org/datasets/ds006169}{OpenNeuro} and
\href{https://osf.io/axz5r/}{OSF}, respectively.

\section{Code availability}
The code necessary for reproducing the main findings of this study is available at \url{https://github.com/caibai36/marmoset-human-vocal-development}. Trained models and test recordings are available at \url{https://huggingface.co/wubin7416850/marmoset-human-vocal-development}.

\bmhead{Acknowledgements}
We thank the Research Resource Division, RIKEN Center for Brain Science, for animal husbandry and care of the marmoset families; Inter Group Corporation for annotating the marmoset vocal recordings; S.~Amano and colleagues for the Japanese family vocalization database; and T.~K.~Turesky, N.~Gaab and colleagues for making the human longitudinal MRI data available.

\bmhead{Author contributions}
B.W. organized the marmoset annotation, processed the data, built the model, performed the analysis and wrote the manuscript. S.N., T.S. and S.S. conceived the project. S.N., T.S., B.W., S.S. and S.T. designed the study. J.P.N., A.U. and M.N. obtained and curated the marmoset recording data. B.W. designed and J.P.N. refined the annotation protocol for the marmoset recordings. S.T. contributed to the early model construction. R.M. advised on the human infant development literature and provided a curated database of infant development studies. T.H. advised on MRI-related aspects. S.N., S.S., T.S., T.H., J.P.N. and M.N. revised the manuscript. T.S. directed the overall project and S.N. and S.S. supervised the research. All authors reviewed and approved the final manuscript.

\bmhead{Funding}
This work was supported by RIKEN Pioneer Project 22.

\bmhead{Competing interests}
The authors declare no competing interests.


\bmhead{Additional information}
Supplementary information is available for this paper.
Correspondence and requests for materials should be addressed to
Bin Wu (\href{mailto:bin.wu@riken.jp}{bin.wu@riken.jp},
\href{mailto:wubin7416850@outlook.com}{wubin7416850@outlook.com}),
Satoshi Nakamura
(\href{mailto:dr.satoshi.nakamura.naist@gmail.com}{dr.satoshi.nakamura.naist@gmail.com}),
or Sakriani Sakti (\href{mailto:ssakti@is.naist.jp}{ssakti@is.naist.jp}).

\setcounter{figure}{0}
\renewcommand{\thefigure}{\arabic{figure}}
\renewcommand{\figurename}{Extended Data Fig.}

\begin{figure}[t]
  \centering
  \includegraphics[width=0.79\linewidth]{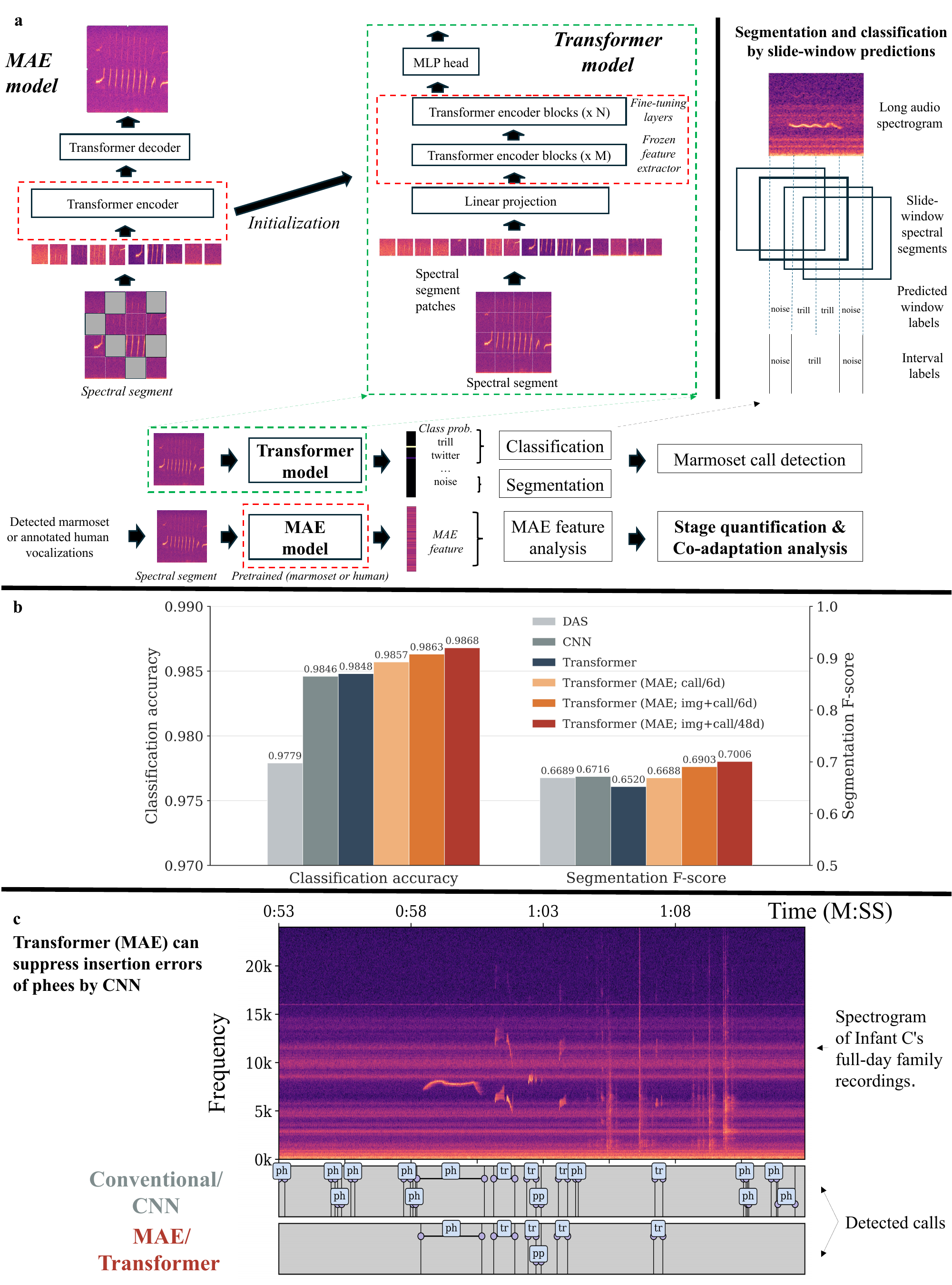}
  \caption{\small \textbf{MAE model evaluated by marmoset call detection.} \textbf{a},~The MAE model for marmoset and human vocalization analysis. (1)~MAE pretraining with reconstruction of randomly masked patches. (2)~Transformer fine-tuning for call segmentation and classification. (3)~MAE feature analysis: the pretrained models extract features from detected marmoset vocalizations and annotated human vocalizations for developmental and communication analyses. \textbf{b},~Classification and segmentation performance across models. Deep Audio Segmenter (DAS) used the default marmoset settings from~\cite{Steinfath2021Fast}. CNN is a single-stream version of the two-stream model in~\cite{Oikarinen2019Deep}. The Transformer used six layers (best on our development set). The Transformer~MAE used 12~layers: the first six are the frozen pretrained MAE extractor, and the next six match the Transformer. ``img'' denotes ImageNet pretraining to improve feature generalization across datasets and environments; ``6d'' and ``48d'' denote 6 and 48~days of infant~B's full-day marmoset recordings used for MAE pretraining. We used classification accuracy and segmentation F-score, following the total accuracy and boundary F-score evaluation of~\cite{Oikarinen2019Deep,Wu2025Learning}. \textbf{c},~The MAE-based Transformer eliminated a systematic CNN confusion between marmoset phee calls and the constant-frequency fan noise of full-day recording booth~4, where the infant~C and~F families were housed.}
  \label{efig:model}
\end{figure}

\begin{figure}[t]
  \centering
  \includegraphics[width=\linewidth]{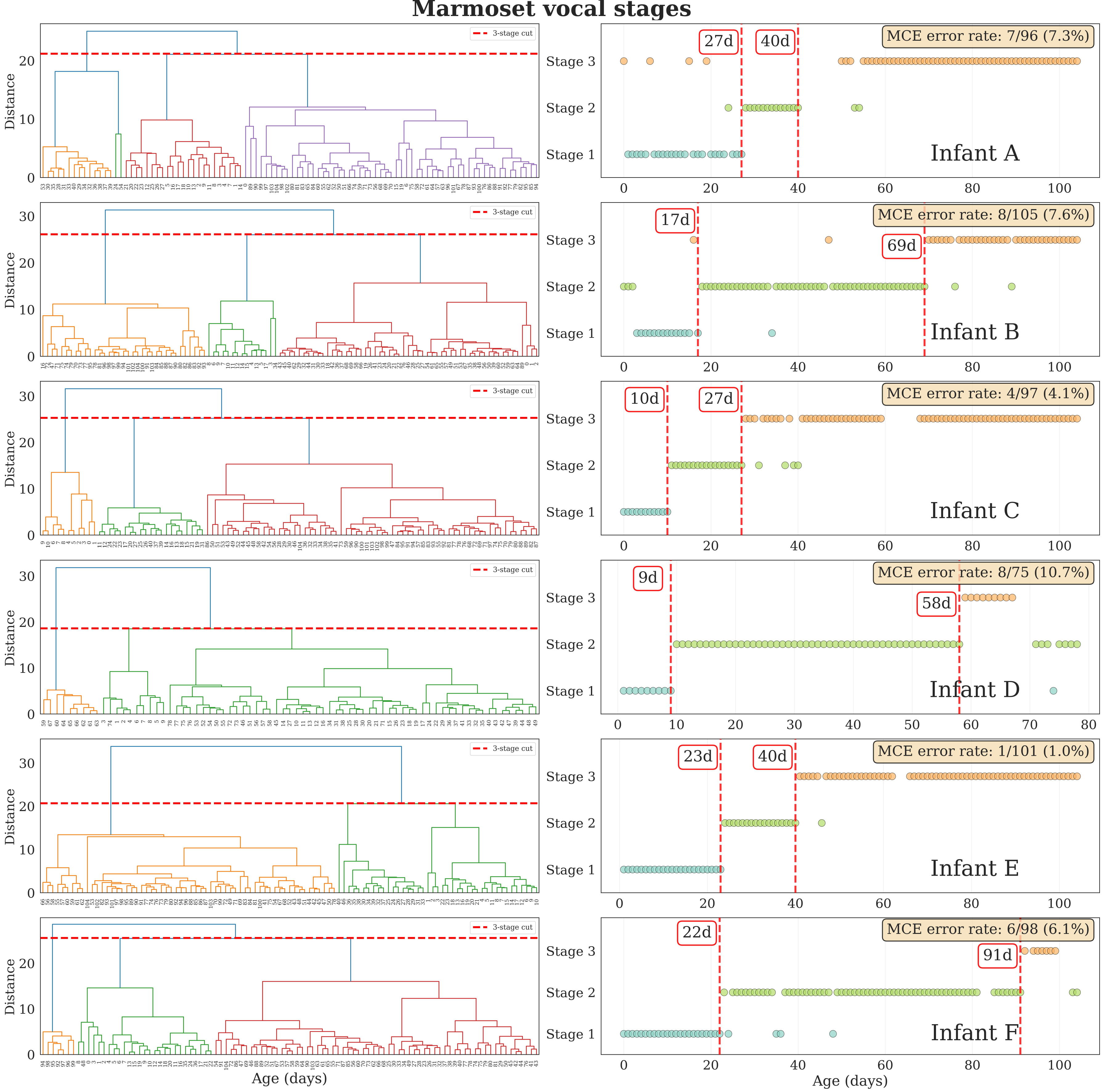}
  \caption{\small \textbf{Marmoset vocal stages of infants~A--F and their families.} Dendrograms from hierarchical clustering, MCE error rates, and stage boundaries are shown for each family. Days~24 and~54 are two single-day outliers when cutting at four stages.}
  \label{efig:dev_marmoset}
\end{figure}

\begin{figure}[t]
  \centering
  \includegraphics[width=0.95\linewidth]{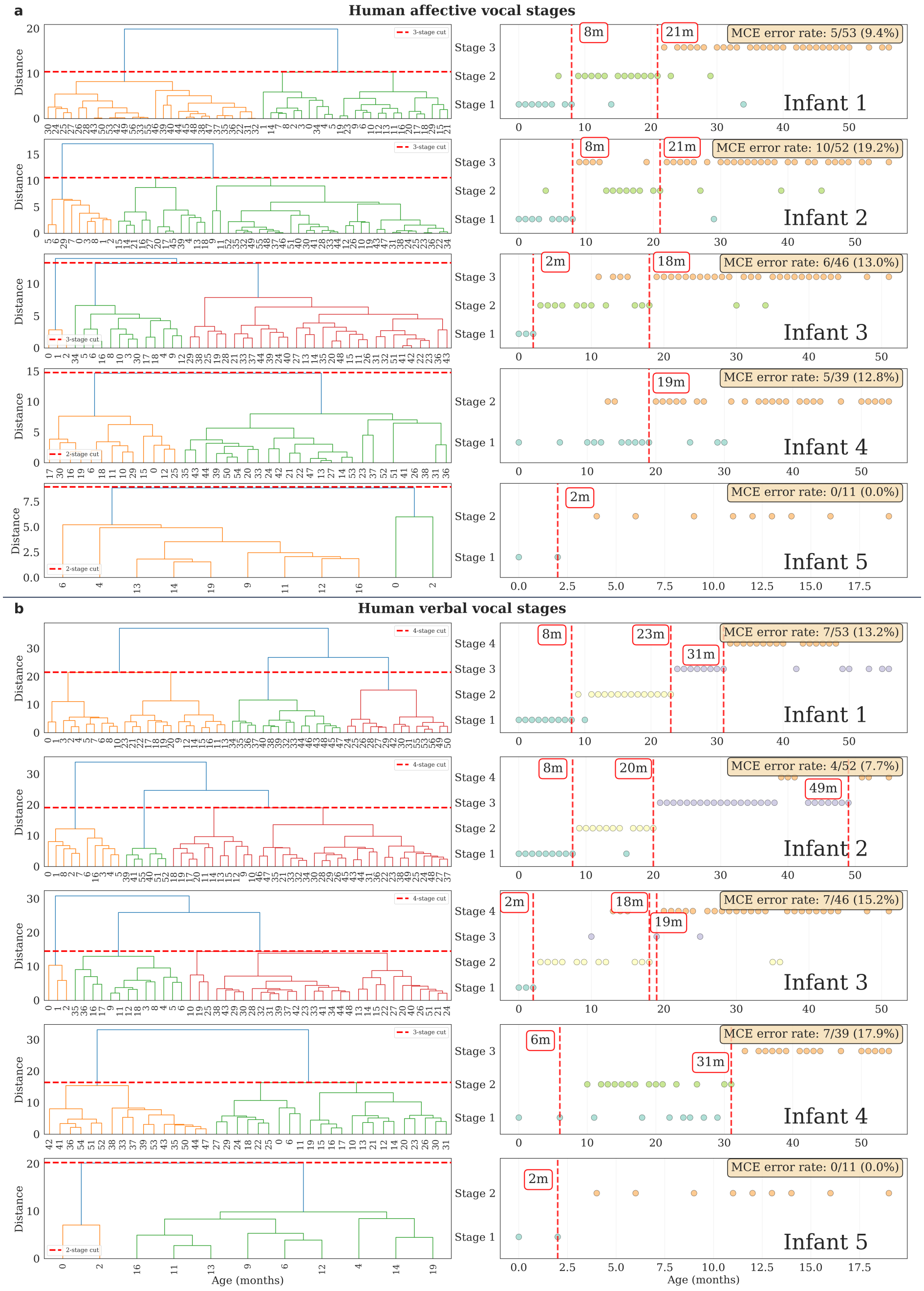}
  \caption{\small \textbf{Human vocal stages of infants~1--5 with their families.} \textbf{a},~Human affective vocal stages showing dendrograms from hierarchical clustering, MCE error rates, and stage boundaries for each family. \textbf{b},~Human verbal vocal stages showing dendrograms from hierarchical clustering, MCE error rates, and stage boundaries for each family. Later verbal stages may be less stable than early ones, likely reflecting greater verbal complexity. The verbal clustering used the top-12 most frequent moras (Extended Data Fig.~\ref{efig:topn} for sensitivity analysis across different top-$k$).}
  \label{efig:dev_human}
\end{figure}

\begin{figure}[t]
  \centering
  \includegraphics[width=\linewidth]{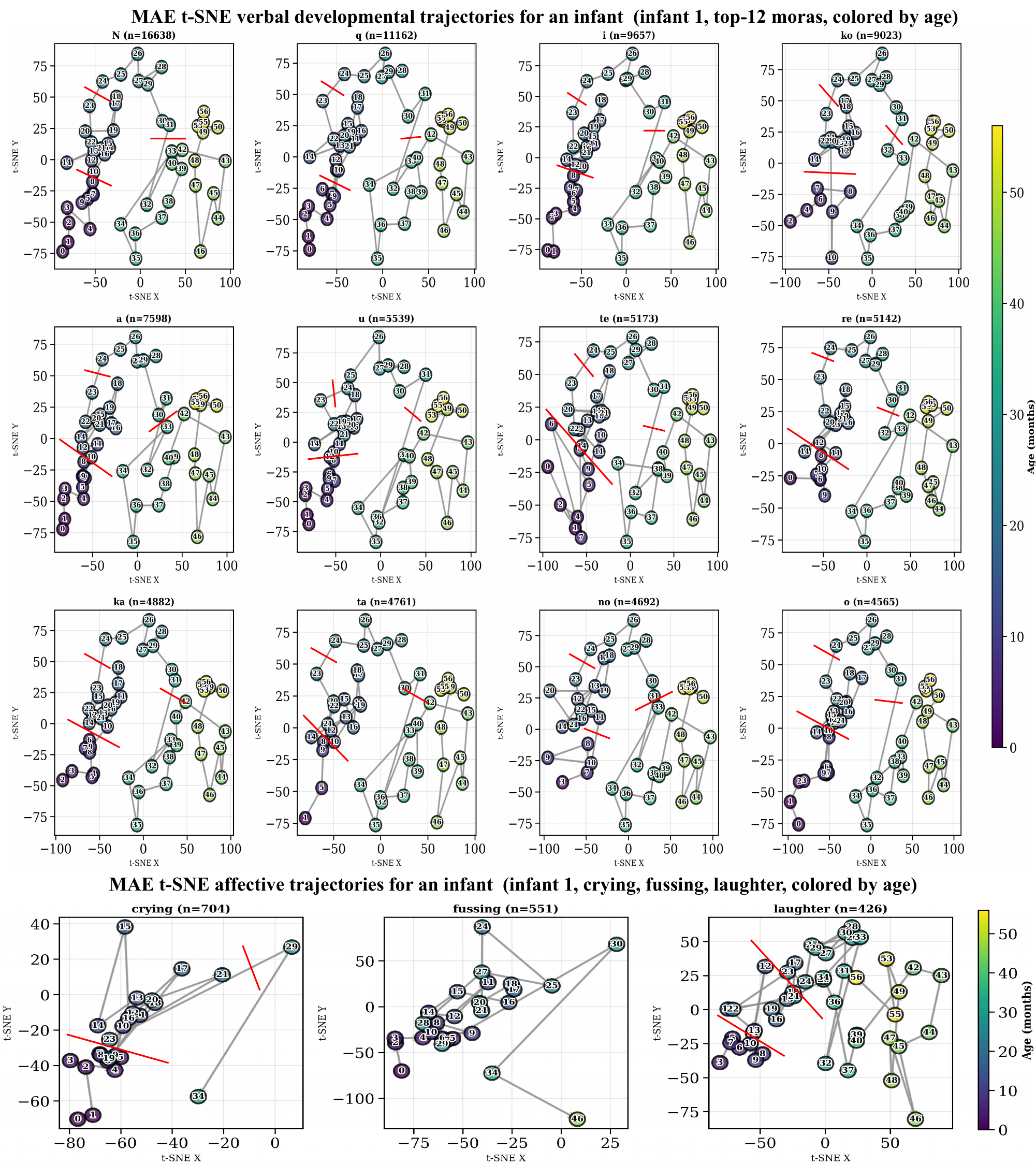}
  \caption{\small \textbf{MAE t-SNE centroid developmental trajectories for verbal and affective vocalizations of human infant~1 (the most complete in months; top-12 most frequent moras; count coverage in Extended Data Fig.~\ref{efig:decline}a).} Each mora's centroid migrates systematically through the feature space with age (colour gradient, early to late months), tracing an acoustic developmental trajectory that count statistics alone cannot capture. Affective trajectories (top-3 most frequent non-verbal types; others omitted) are estimated from fewer samples---hundreds per affective type versus thousands per verbal mora---so their centroids are correspondingly noisier. Red lines mark stage boundaries.}
  \label{efig:dev_human_trajectories}
\end{figure}

\begin{figure}[t]
  \centering
  \includegraphics[width=\linewidth]{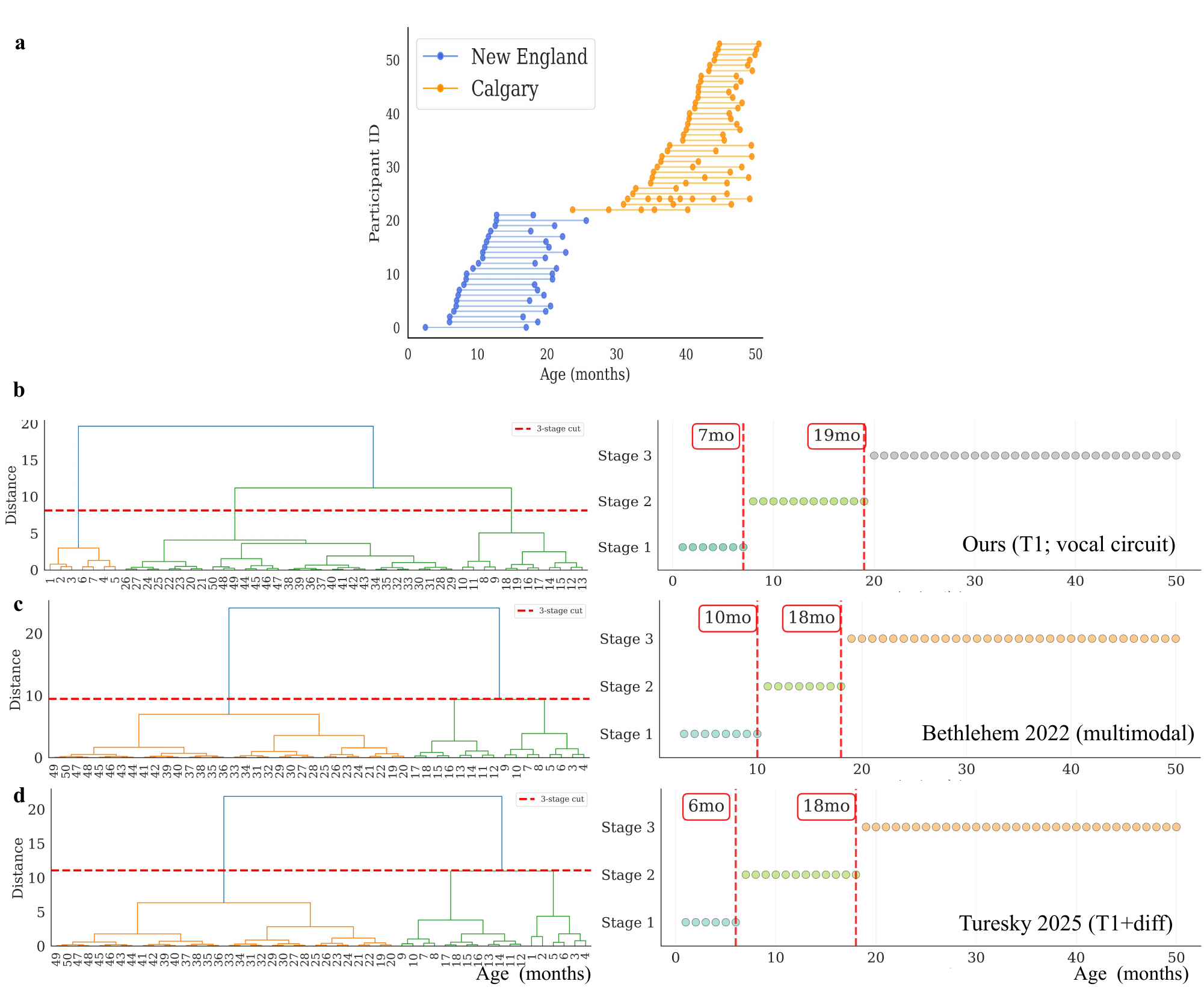}
    \caption{\small \textbf{MRI T1 dataset~\cite{Turesky2025Longitudinal}, LMM fitting of six vocal circuits, and stage quantification across three MRI studies of different fitted brain measures.} \textbf{a},~Age distribution of the longitudinal MRI dataset used for stage quantification (panel~\textbf{b}), combining the New England (blue) and Calgary (orange) cohorts~\cite{Turesky2025Longitudinal}: 117~T1-weighted scans (dots) from 52~infant/child participants with $\geq$2~scans before month~50. \textbf{b},~MRI stages derived from 6-dimensional vocal-circuit spline-based LMM volumes marginalized over sex and cohort, fit on the first 50~postnatal months. Volumes were segmented with Infant FreeSurfer throughout (single pipeline, avoiding the segmentation-tool transition at month~50). \textbf{c},~MRI stages derived from 8-dimensional GAMLSS volumes (white matter, grey matter, subcortical grey matter, and ventricles; sex-stratified)~\cite{Bethlehem2022Brain}, with parameters available from month~3. \textbf{d},~MRI stages derived from 7-dimensional volumetric, surface-based, and diffusion LMM measures~\cite{Turesky2025Longitudinal}, extracted from published growth curves via WebPlotDigitizer.}
  \label{efig:dev_mri}
\end{figure}

\begin{figure}[t]
  \centering
  \includegraphics[width=\linewidth]{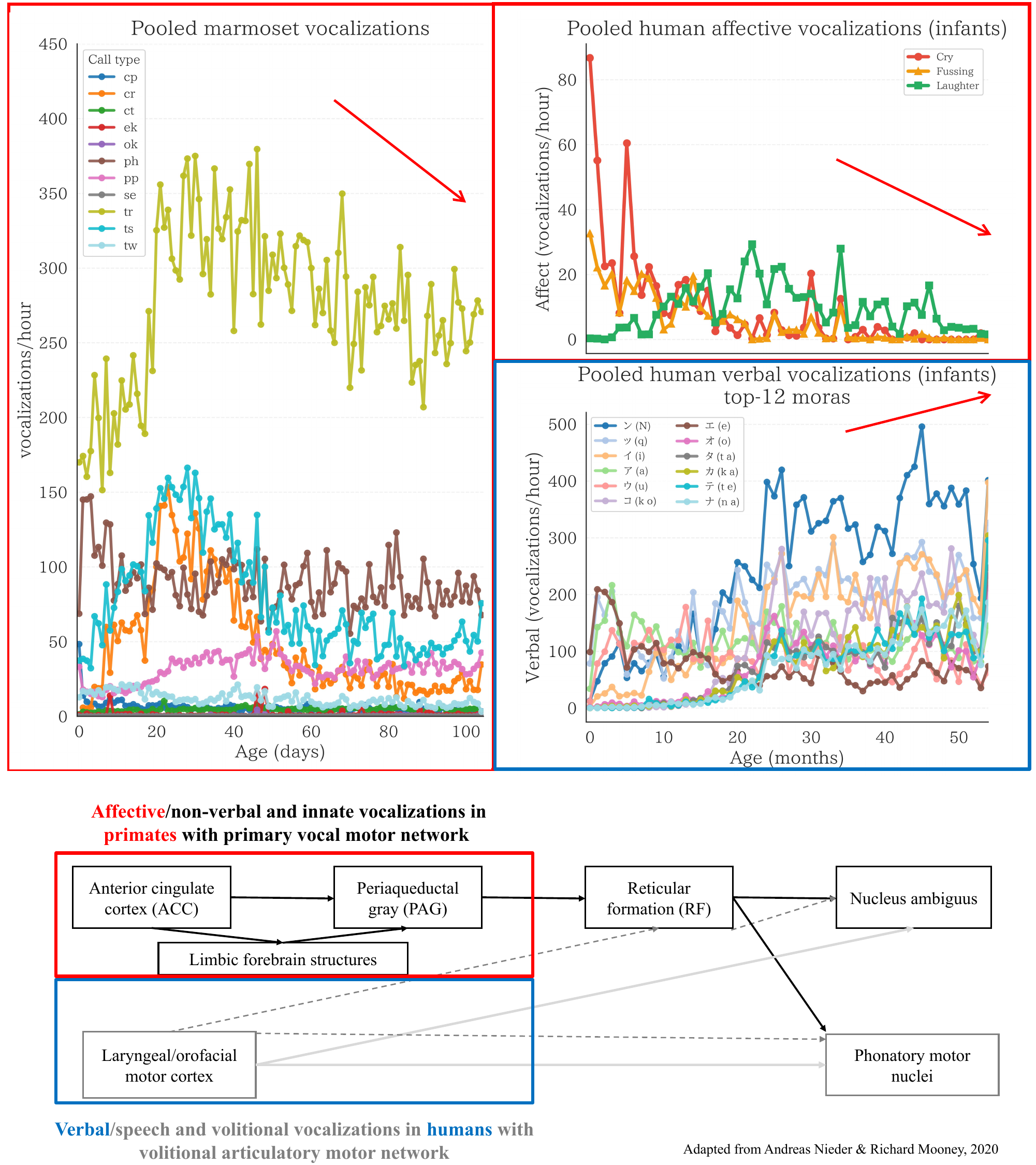}
  \caption{\small \textbf{Decline of marmoset and human affective vocalizations at later stages, versus continued development of human verbal vocalizations.} Pooled across six marmoset families (days~0--104) and five human infants (months~0--${\sim}$50). In our family recordings, human verbal and marmoset vocalizations were highly voluble (hundreds per hour across many types), while human affective vocalizations were comparatively infrequent in the natural distribution.  Brain circuit schematic based on~\cite{Nieder2020neurobiology}.}
  \label{efig:decline}
\end{figure}

\begin{figure}[t]
  \centering
  \includegraphics[width=0.93\linewidth]{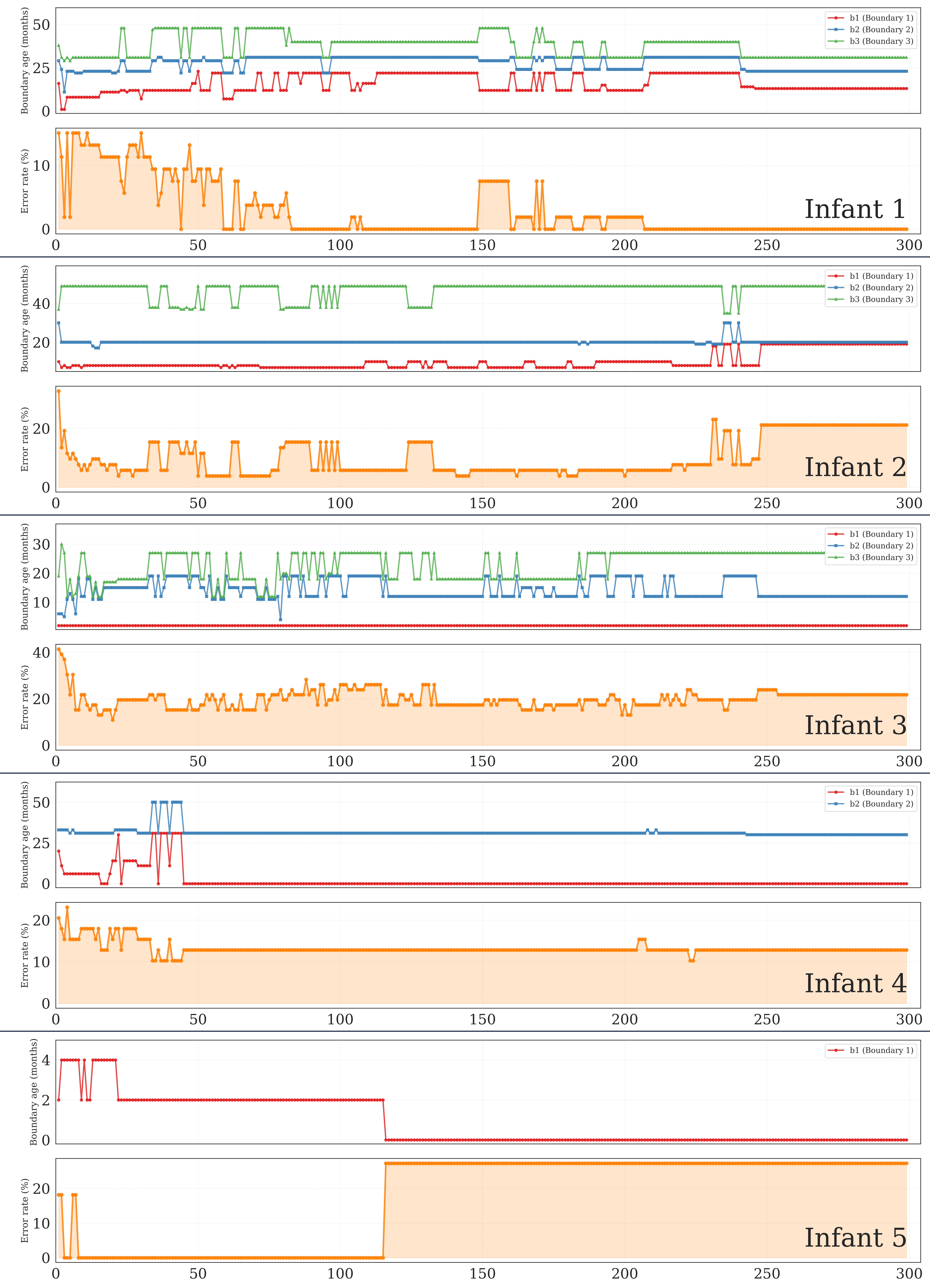}
  \caption{\small \textbf{Sensitivity analysis of human infant verbal-stage quantification over top-$k$ moras.} Stage boundaries and MCE error rates as a function of the top-$k$ ($k$ = 1---300) most frequent moras in the behavior vector (concatenations of MAE t-SNE features and count ratios), for infants~1--5. The MCE error rate identifies a suitable $k$---neither too small (insufficient information) nor too large (noise from low-frequency moras). Stage boundaries at a suitable $k$ concentrate on only a few candidate ages and rarely fall elsewhere, even when the number of candidates across $k$ exceeds the chosen cluster count. Across families, candidate boundaries cluster around months~2, 8, 18, and~31 (and a few others).}
  \label{efig:topn}
\end{figure}

\begin{figure}[t]
  \centering
  \includegraphics[width=0.88\linewidth]{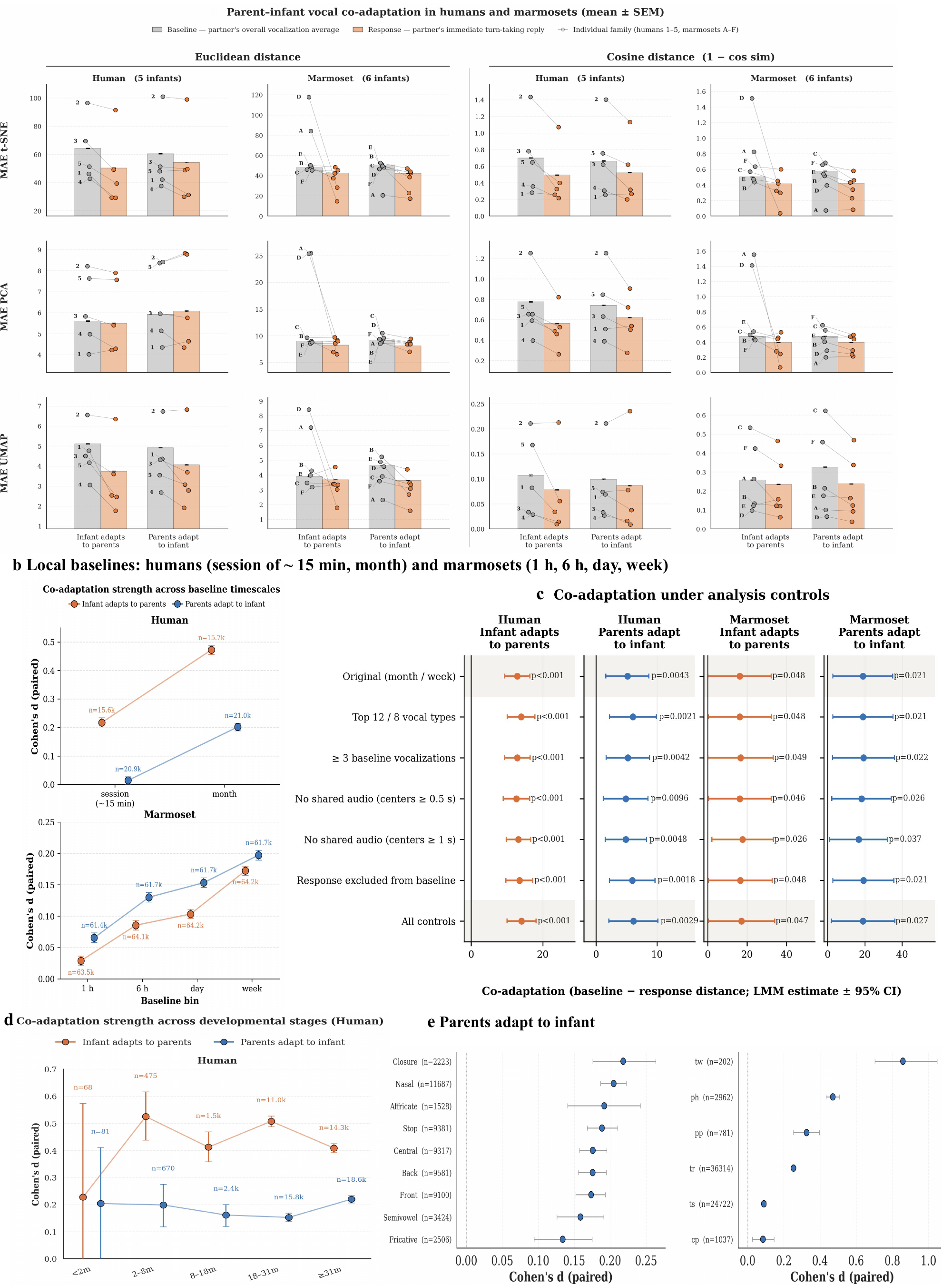}
  \caption{\fontsize{6.3}{8}\selectfont \textbf{Additional results on social co-adaptation.} \textbf{a}, Co-adaptation (response~$<$~baseline distances) largely holds across features (t-SNE, PCA, UMAP) and distances (Euclidean, cosine) for pooled families (grey-to-orange bars, humans~1--5, marmosets~A--F; grey-to-orange dots for individual families), except human parent-to-infant adaptation in PCA feature (Euclidean), which is comparatively weaker, possibly because infant-directed speech involves exaggerated prosody (e.g., pitch) rather than merely convergence toward the infant's specific vocal units. All features are 2-dimensional, suppressing noise and redundancy. \textbf{b}, Baseline window choices. Adaptation strength (baseline $-$ response; 95\% bootstrap CI) across baseline timescales: humans (session, month) and marmosets (1~h, 6~h, day, week) with all controls. The effect increases with longer baseline windows, as shorter windows capture short-term adaptation and underestimate co-adaptation; monthly (human) and weekly (marmoset) windows are the conventional developmental units. \textbf{c}, Analysis controls. Co-adaptation effect (baseline $-$ response; LMM estimate of ($-\beta$) $\pm$ 95\% CI; Method section~\ref{sec:coadaptation_lmm}) remains significant in all four conditions and both species under every control: top call types only, baselines of $\geq$3 vocalizations, no shared audio segment between turn-taking pairs (centers $\geq$0.5~s and $\geq$1~s), response excluded from baseline, and all controls combined.
\textbf{d},~Two-peak developmental dynamics of human co-adaptation under a finer 5-stage division, measured as Cohen's $d$ (baseline~$-$~response; 95\% bootstrap CI). \textbf{e},~Adult adaptation to infant across distinctive features (Cohen's $d$, 95\% bootstrap CI).}
  \label{efig:adaptation_additional}
\end{figure}

\begin{figure}[t]
  \centering
  \includegraphics[width=\linewidth]{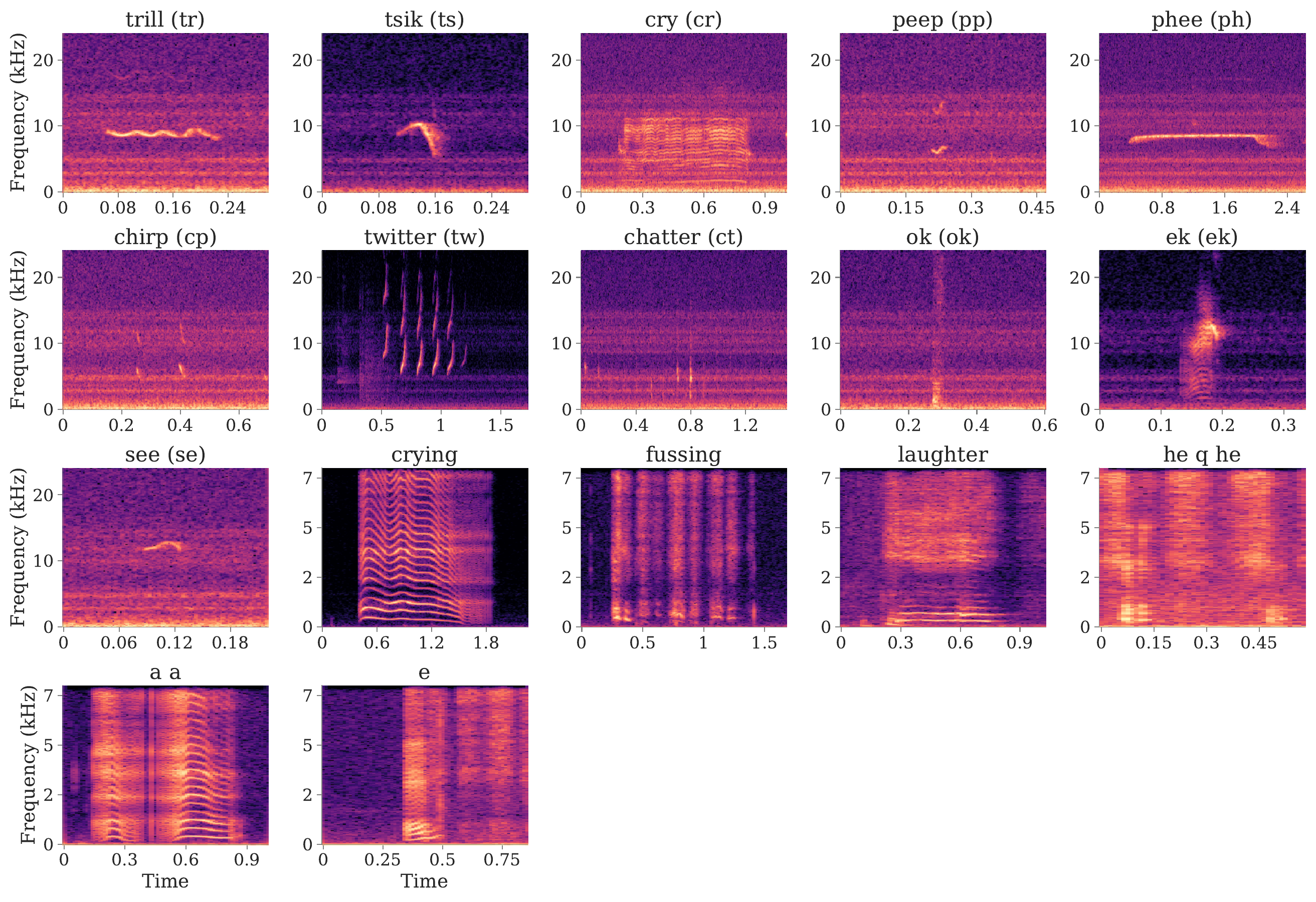} 
  \caption{\small Spectrograms of 11 marmoset vocalization types (abbreviations in parentheses) and the most frequent human infant vocalization types (3 affective, 4 verbal). Human verbal vocalizations tend to be more continuous (e.g., the two-mora segment ``a~a''), whereas human affective and marmoset vocalizations are typically discrete. Marmoset calls were drawn from the test set (Section~\ref{sec:segmentation_classification}), except a rare chatter call taken from the training set. Human infant vocalizations are from the annotated Japanese infant dataset~\cite{Amano2009Development}: verbal vocalizations, cry, and fussing were sampled from month~0, and laughter from a later month. The \textit{q} in ``he~q~he'' denotes a geminate consonant (sokuon)---a short pause between the repeated mora \textit{he}---following the Kaldi CSJ pronunciation dictionary~\cite{Povey2011Kaldi}.}
  \label{efig:data_example}
\end{figure}

\setcounter{table}{0}
\renewcommand{\thetable}{\arabic{table}}
\renewcommand{\tablename}{Extended Data Table}

\begin{table*}[t]
  \centering
  \caption{\textbf{Dataset statistics for MAE analysis and pretraining, marmoset and human families.} \textbf{a},~Marmoset family recordings for MAE analysis (infants~A--F). \textbf{b},~Human family recordings for MAE analysis (infants~1--5), where verbal units come from infants (last two months of each family excluded in analysis and reserved for development and test sets of MAE pretraining). \textbf{c},~MAE pretraining splits for marmoset (infant~B). \textbf{d},~MAE pretraining splits for human (infant~1; dev/test pooled over infants~1--5). Vocal segments include verbal, affective, and other non-verbal segments. Across all marmoset families, each day's recording (14--18~h) captures the full daily vocal-activity window, with silent night-time margins at both ends (marmosets are near-silent during sleep).}
  \label{etab:data_stat}

  \textbf{a. Marmoset family recordings for MAE analysis} \\[2pt]
  \small
  \setlength{\tabcolsep}{4pt}
  \begin{tabular}{@{}lrrrrrr@{}}
    \toprule
    \textbf{Dataset}
    & \textbf{Infant A} & \textbf{Infant B} & \textbf{Infant C}
    & \textbf{Infant D} & \textbf{Infant E} & \textbf{Infant F} \\ \midrule
    \textbf{Age range (days)}
    & 0--104 & 0--104 & 0--104
    & 0--78  & 0--104 & 0--104 \\
    \textbf{\# Recorded days}
    & 96     & 105    & 97
    & 75     & 101    & 98     \\
    \textbf{Rec. time (h:m)}
    & 1382:16 & 1620:50 & 1461:57
    & 1256:26 & 1772:11 & 1495:31 \\
    \textbf{Avg rec.\ time/day}
    & 14:23:55 & 15:26:11 & 15:04:18
    & 16:45:09 & 17:32:47 & 15:15:37 \\
    \textbf{\# Calls}
    & 800,540 & 1,075,464 & 1,090,098
    & 405,359 & 976,571   & 747,375 \\
    \textbf{Calls/hour}
    & 579.15 & 663.52 & 745.64
    & 322.62 & 551.05 & 499.74 \\ \bottomrule
  \end{tabular}
  \normalsize

  \vspace{10pt}
  \textbf{b. Human family recordings for MAE analysis} \\[2pt]
  \small
  \begin{tabular}{@{}lrrrrr@{}}
    \toprule
    \textbf{Dataset}
      & \textbf{Infant 1} & \textbf{Infant 2} & \textbf{Infant 3}
      & \textbf{Infant 4} & \textbf{Infant 5} \\ \midrule
    \small\textbf{Age range (months)}
      & \small 0--56 & \small 0--55 & \small 0--51
      & \small 0--54 & \small 0--19 \\
    \small\textbf{\# Recorded months}
      & \small 53    & \small 52    & \small 46
      & \small 39    & \small 11    \\
    \small\textbf{Recording time}
      & \small 56:49:11 & \small 52:10:34 & \small 63:54:47
      & \small 38:10:57 & \small 20:01:32 \\
    \small\textbf{Avg rec.\ time/month}
      & \small 1:04:19 & \small 1:00:12 & \small 1:23:21
      & \small 0:58:44 & \small 1:49:13 \\
    \small\textbf{\# Utterances}
      & \small 81,027  & \small 67,140  & \small 60,170
      & \small 30,794  & \small 18,812  \\
    \small\textbf{\# Verbal units}
      & \small 204,243 & \small 157,081 & \small 144,623
      & \small 102,110 & \small 21,458  \\
    \small\textbf{\# Affective units}
      & \small 2,680   & \small 1,922   & \small 2,501
      & \small 1,078   & \small 850     \\ \bottomrule
  \end{tabular}

  \vspace{10pt}
  \textbf{c. Marmoset MAE pretraining data (Infant B, postnatal days 105–152)} \\[2pt]
  \small
  \begin{tabular}{@{}llll@{}}
    \toprule
    \textbf{Data division}      & \textbf{Train}  & \textbf{Dev}   & \textbf{Test}  \\ \midrule
    \textbf{\# Days}            & 48               & 1              & 1              \\
    \textbf{Recording time}     & 639:38:00        & 17:45:57       & 18:38:12       \\
    \textbf{\# Call segments}   & 398,530          & 9,725          & 19,246         \\
    \textbf{\# ImageNet images} & 1,281,167        & 50,000         & 100,000        \\ \bottomrule
  \end{tabular}

  \vspace{10pt}
  \textbf{d. Human MAE pretraining data (Infant 1; dev/test pooled across Infants 1--5)} \\[2pt]
  \small
  \begin{tabular}{@{}llll@{}}
    \toprule
    \textbf{Data division}      & \textbf{Train}  & \textbf{Dev}      & \textbf{Test}     \\ \midrule
    \textbf{Infants}            & Infant 1         & Infants 1--5      & Infants 1--5      \\
    \textbf{\# Recorded months} & 53               & 5                 & 5                 \\
    \textbf{Recording time}     & 56:49:11         & 3:12:52           & 7:00:31           \\
    \textbf{\# Utterances}      & 81,027           & 2,103             & 5,901             \\
    \textbf{\# Vocal segments}  & 465,500          & 14,803            & 36,481            \\
    \textbf{\# ImageNet images} & 1,281,167        & 50,000            & 100,000           \\ \bottomrule
  \end{tabular}
\end{table*}

\end{document}